\documentclass[journal,twoside,web]{ieeecolor}
\usepackage{generic}
\usepackage{cite}
\usepackage{amsmath,amssymb,amsfonts}
\usepackage{graphicx}
\usepackage{algorithm,algorithmic}
\usepackage{hyperref}
\usepackage{bm}
\usepackage[compact]{titlesec}
\hypersetup{hidelinks=true}
\usepackage{textcomp}
\def\BibTeX{{\rm B\kern-.05em{\sc i\kern-.025em b}\kern-.08em
    T\kern-.1667em\lower.7ex\hbox{E}\kern-.125emX}}
\newtheorem{lem}{Lemma}
\newtheorem{thm}{Theorem}
\newtheorem{rem}{Remark}

\def\diag{\mathrm{diag}}
\def\R{\mathbb{R}}
\def\G{\mathcal{G}}
\def\Vset{\mathcal{V}}
\def\Eset{\mathcal{E}}
\def\Wset{\mathcal{W}}
\def\col{\operatorname{col}}
\def\softplus{\operatorname{softplus}}

\def\Ds{\displaystyle}

\titlespacing{\section}{0pt}{6pt}{3pt}
\titlespacing{\subsection}{0pt}{5pt}{2pt}
\titlespacing{\subsubsection}{0pt}{4pt}{2pt}
\renewcommand\baselinestretch{0.9}

\makeatletter
\def\ps@clean{%
    \def\@oddhead{\hfill\thepage}%
    \def\@evenhead{\thepage\hfill}%
    \def\@oddfoot{}%
    \def\@evenfoot{}%
}
\makeatother

\begin{document}
\title{Consensus-Based Distributed Learning of Graph Neural Networks}
\author{\vspace{-0.5em} Jingyao Zhang, Hyo-Sung Ahn, {\it Senior Member, IEEE}, and Seung-Beom Won \vspace{-1.5em}
\thanks{This work was supported by the InnoCORE program (POLAR-AI) of the Ministry of Science and ICT. {\it (Corresponding author: Hyo-Sung Ahn)}.}
\thanks{Jingyao Zhang, Hyo-Sung Ahn, and Seung-Beom Won are with the Department of Mechanical and Robotics Engineering, Gwangju Institute of Science and Technology (GIST), Gwangju 61005, South Korea (e-mail:
jingyaozhang@gist.ac.kr; hyosung@gist.ac.kr; sbwon1916@gm.gist.ac.kr).}
}

\maketitle
\pagestyle{clean}
\thispagestyle{clean}

\begin{abstract}
It is generally challenging to learn graph neural networks (GNNs) in a distributed way, since the message passing makes the loss function not separable with respect to the nodes, so that each node cannot obtain the required gradient locally.
This paper is thus motivated to address the distributed learning problem of GNNs. A distributed backpropagation method is first derived for the GNNs with a shared parameter matrix and the loss function on the outputs at every propagation step, 
such that each node can obtain the exact block gradient based on its own information and the information received from its neighbors. A consensus-based distributed learning algorithm is then designed by using the obtained block gradient. The rigorous convergence analysis is provided to show that, under a constant stepsize, the local parameter copies of all the nodes stay in the constraint set and asymptotically reach the exact consensus, and simultaneously every cluster point of their average is a stationary point of the centralized learning problem. Further, the proposed distributed learning methods and results are extended to the GNNs with step-dependent parameter matrices. A simulation test is performed on the Cora citation network to verify the effectiveness of the distributed learning method.
\end{abstract}


\section{Introduction}
\label{sec1}
Graph neural networks (GNNs) have been considered an effective method for learning over the graph-structured data \cite{sgt:09}. 
GNNs can update the representation of every node step by step through the message passing \cite{gsr:17}. To be specific, the representations of the neighboring nodes are aggregated and then transformed with a parameterized nonlinear function shared by all the nodes.
As a result, the structural information of the graph is incorporated into the representations \cite{kw:17,wpc:21,gil:20}. 
Due to their capability of exploiting the graph structure, GNNs have been successfully applied in, e.g., molecules \cite{gsr:17}, citation networks \cite{kw:17}, recommender systems \cite{yhc:18}, traffic networks \cite{yyz:18}, robot swarms \cite{tgp:19}, and wireless networks \cite{ssz:21,lyd:23}. 

During the past decade, extensive efforts have been devoted to the design and analysis of GNNs (see the surveys of, e.g., \cite{wpc:21,gil:20} for a comprehensive introduction). 
Among them, the learning of GNNs is a key problem. Specifically, the parameter matrices of GNNs are learned by minimizing a loss function that measures the discrepancy between the outputs of the nodes and their targets (see, e.g., \cite{kw:17,gsr:17}). 
The learning of GNNs generally relies on the backpropagation, through which the output errors are propagated backward, and the gradient of the loss function with respect to the parameter matrix is obtained. 
Based on this gradient, the parameter matrix is updated by some gradient-based methods. 

The learning of GNNs is often carried out in a centralized manner (see, e.g., \cite{kw:17,gsr:17,ltb:16}). 
In other words, a central node having access to the data of all the nodes performs the forward propagation, the backpropagation, and the parameter update. Thus, this kind of learning of GNNs is essentially the same as that of the conventional neural networks, although the GNN itself is defined over the graph.
However, such a centralized learning method becomes impractical for large-scale graphs. On the one hand, the central node has to store the data of all the nodes and to perform the forward propagation and the backpropagation over the entire graph. 
Thus, its storage and computational burdens grow with the size of the graph. 
On the other hand, all the nodes have to exchange their data with the central node, which may be impossible when the data of each node are private. Therefore, it is necessary to consider the learning of GNNs in a distributed manner, i.e., the forward propagation, the backpropagation, and the parameter update are carried out by multiple computing units, each of which only has its own data and exchanges information with the others (see, e.g., \cite{zmw:20,lyy:23,kch:24,hbh:21,ssdl:21,ozcvss:24,sal:25,ggr:22}).

Despite the developments of the distributed learning of GNNs in, e.g., \cite{zmw:20,lyy:23,kch:24,hbh:21,ssdl:21,ozcvss:24,sal:25,ggr:22}, several limitations still exist. 
To be specific, in the distributed learning of GNNs in, e.g., \cite{zmw:20,lyy:23,kch:24,hbh:21}, the computation is distributed over multiple computing units, each of which has a local copy of the parameters, but the local parameter copies of all the computing units are still unified by a central unit or by the global averaging. 
Hence, the learning is not fully distributed. 
In addition, although the local parameter copies are updated through the information exchange without any central node in \cite{ssdl:21,ozcvss:24,sal:25,ggr:22}, the convergence results of them are limited. In \cite{ssdl:21}, the whole graph is partitioned among a small number of computing units, each of which holds a subgraph, and the local parameter copies are updated by a distributed gradient method. 
If a constant stepsize is used in the distributed gradient method, the local parameter copies can only be guaranteed to converge to a neighborhood of the stationary points. The exact convergence requires a diminishing stepsize, which may reduce the convergence speed. In \cite{ozcvss:24,sal:25}, the computing units are the nodes of the graph themselves, and the local parameter copies are updated by the distributed stochastic gradient methods. However, no convergence guarantee is provided. It remains unclear how to guarantee the exact consensus of the local parameter copies and the stationarity of their average under a constant stepsize. The distributed learning in \cite{ggr:22} mainly focuses on the linear part of a wide and deep GNN, while the nonlinear part is learned in a centralized manner. However, the nonlinear part is the essential component of GNNs, for which the design and analysis of distributed learning become more challenging.

The above-mentioned limitations motivate us to develop a new distributed learning method of GNNs. In this method, the parameters are learned by the nodes of the graph themselves, each of which has a local parameter copy and updates it through the information exchange with its neighbors without any central node. Moreover, the exact consensus of the local parameter copies and the stationarity of their average are guaranteed under a constant stepsize. However, this is nontrivial because of the following two difficulties. 

The first difficulty lies in the computation of the gradient. A commonly-used way to learn the parameters by the nodes is to resort to the consensus optimization methods in, e.g., \cite{no:09,nop:10,yyw:19}, in which each node updates its local parameter copy by using the gradient of its own objective function. However, these methods require the objective function of each node to depend only on its own local parameter copy. 
This is not the case for GNNs. Because of the representation aggregation, the loss function of each node depends on the local parameter copies of not only itself but also the neighboring nodes. 
Thus, the block gradient of the loss function with respect to the local parameter copy of a node cannot be computed by this node alone. 
Although the distributed backpropagation has been proposed in \cite{ssdl:21,ozcvss:24} to address this problem, no explicit formulation is given in \cite{ssdl:21}, and the results of \cite{ssdl:21,ozcvss:24} only apply to the case where the loss function is defined on the outputs at the last propagation step.
For the GNNs with the outputs supervised at every propagation step, it remains unknown how to obtain the exact block gradient in a distributed manner.

The second difficulty lies in the convergence of distributed learning even if the exact block gradient of each node is available. On the one hand, the loss function of GNNs is generally nonconvex, and thus the consensus optimization results for the convex objective functions in, e.g., \cite{no:09,nop:10} cannot be applicable. 
On the other hand, it is difficult for the distributed gradient methods with a constant stepsize to guarantee the exact consensus of the local parameter copies and the stationarity of their average (see, e.g., \cite{yly:16,zy:18}). 
The gradient-tracking methods in, e.g., \cite{xzs:15,nos:17,ql:18,pn:21,psxn:21} and their extensions to the nonconvex constrained problems in, e.g., \cite{dls:16,tt:17,ss:19} can achieve the exact convergence under a constant stepsize. 
However, their convergence analysis relies on the separability of the objective function, i.e., the objective function is the sum of local objective functions, each of which depends only on the local parameter copy of one node. 
This is not the case for the distributed learning of GNNs, where the loss function is non-separable. Hence, the convergence analysis of the gradient-tracking methods needs to be re-established for the distributed learning of GNNs.

Motivated by the above-mentioned observations, we propose a consensus-based distributed learning method of GNNs in this paper. A distributed backpropagation method is first developed to obtain the exact block gradient of each node. A consensus-based distributed learning algorithm is designed. The convergence of the distributed learning is rigorously proved under a constant stepsize. In comparison with the existing results of the distributed learning of GNNs in, e.g., \cite{ssdl:21,ozcvss:24,sal:25,ggr:22} and the consensus optimization in, e.g., \cite{dls:16,tt:17,ss:19}, the main contributions of this paper are summarized as follows.

\begin{enumerate}
\item  A distributed backpropagation is proposed for the GNNs with a shared parameter matrix and the loss function on the outputs at every propagation step. 
Each node can obtain its exact block gradient  by using the local computation and the information exchange with its neighbors, even though the loss function is non-separable. 
This is achieved by a tensor-based derivation with respect to the matrix variables.
In \cite{ssdl:21,ozcvss:24}, the distributed backpropagation is derived only for the case that the loss function is defined on the outputs at the last propagation step. In contrast, the proposed one applies to the loss function on the outputs at every propagation step, which covers the former as a special case.
To the best of our knowledge, this is the first time that an explicit distributed backpropagation is proposed for these GNNs.

\item A consensus-based distributed learning algorithm is designed by combining the projected gradient method, the gradient-tracking method, and the weighted averaging among neighbors. By a Lyapunov-like analysis, it is rigorously proved that, under a constant stepsize, the local parameter copies of all the nodes stay in the constraint set and asymptotically reach the exact consensus, and every cluster point of their average is a stationary point of the centralized learning problem. 
Different from the nonconvex consensus optimization in, e.g., \cite{dls:16,tt:17,ss:19}, whose analysis relies on the separability of the objective function, our convergence analysis is established for the non-separable loss function of GNNs by exploiting the Lipschitz continuity of the gradients and their relation to the gradient of the centralized loss function.

\item The proposed distributed backpropagation, learning algorithm, and convergence analysis are extended to the GNNs with step-dependent parameter matrices and step-dependent dimensions of the representations.  
In particular, when only the outputs at the last propagation step are supervised, this extension covers the standard GNNs considered in \cite{ssdl:21,ozcvss:24} as a special case.
In addition, the exact consensus and the stationarity of the local parameter copies are also guaranteed under a constant stepsize, which cannot be obtained in \cite{ssdl:21,ozcvss:24}. 
In contrast with \cite{ggr:22}, where only the linear part of the GNN is learned in a distributed manner while the nonlinear part is learned in a centralized manner, the proposed method can learn the entire nonlinear GNN in a distributed manner.
\end{enumerate}

The remainder of this paper is organized as follows. Section \ref{sec2} formulates the distributed learning problem and Section \ref{sec3} develops the distributed backpropagation for the block gradient. Section \ref{sec4} proposes the consensus-based distributed learning algorithm and Section \ref{sec5} establishes its convergence. Section \ref{sec6} extends the proposed method to the GNNs with step-dependent parameter matrices and step-dependent dimensions of the representations. Simulation results on the Cora citation network are presented in Section \ref{sec7}, followed by concluding remarks in Section \ref{sec8}.

{\it Notation:}  
For any finite set $\mathcal S$, $|\mathcal S|$ denotes the number of the elements in $\mathcal S$. 
$\R^{n}$ and $\R^{m\times n}$ denote the sets of $n$-dimensional real vectors and $m\times n$ real matrices, respectively. 
$\mathbf 1_n \in  \R^n$ denotes the vector with all elements equal to one. 
$\diag(d_1,\dots,d_n) \in \R^{n \times n}$ denotes the diagonal matrix with the diagonal elements equal to $d_1,\dots,d_n$.
$I_n \in \R^{n \times n}$ and $0_{m\times n}\in \R^{m \times n}$ denote the identity matrix and the zero matrix, respectively. 
For any vector $v \in \R^n$,  
$[v]_i$ denotes its $i$th element and
$\|v\|_2$ denotes its Euclidean norm. For any matrix $X \in \R^{m \times n}$, let $[X]_{i,j}$, $\|X\|_2$, and $\|X\|_F$ denote its element on the $i$th row and the $j$th column, its spectral norm, and its Frobenius norm, respectively. For any matrices $X,Y\in\R^{m\times n}$, $\langle X,Y\rangle_F$ denotes their Frobenius inner product, i.e., $\langle X,Y\rangle_F=\sum_{i=1}^{m}\sum_{j=1}^{n}[X]_{i,j}[Y]_{i,j}$, and hence $\langle X,X\rangle_F=\|X\|_F^2$. For any matrices $X$ and $Y$, $X \otimes Y$ denotes their Kronecker product. For any matrices $X_i, i=1,2,\dots,n$ with the same number of columns, $\col(X_1,\dots,X_n)$ denotes their stacking, i.e., $\col(X_1,\dots,X_n)=[X_1^{\top},\dots,X_n^{\top}]^{\top}$.

For any tensor $\mathcal T$, $\|\mathcal T\|_F$ denotes the square root of the sum of the squares of all its elements. For any third-order tensor $\mathcal T\in\R^{n_1\times n_2\times n_3}$, $[\mathcal T]_{i,j,l}$ denotes its $(i,j,l)$th element. 
For any $\mathcal T \in \R^{n_1\times n_2\times n_3}$ and $v\in\R^{n_1}$, $\mathcal T\bar\times_1 v\in\R^{n_2\times n_3}$ denotes their mode-1 vector product, namely, $[\mathcal T\bar\times_1 v]_{j,l}=\sum_{i=1}^{n_1}[\mathcal T]_{i,j,l}[v]_i$ \cite[Section 2.5]{kb:09}.

For any differentiable scalar function $f$, $\nabla f$, $\nabla_{x}f$, and $\nabla^2 f$ denote its gradient, its gradient with respect to the variable $x$, and its Hessian, respectively. 
In particular, the gradient with respect to a matrix variable $X\in\R^{m\times n}$ is 
described by an $m\times n$ matrix, i.e., $[\nabla_{X}f]_{i,j}=\partial f/\partial[X]_{i,j}$. 
For any differentiable vector-valued function $f(x):\R^{n}\to\R^{m}$, $\partial f/\partial x\in\R^{m\times n}$ denotes its Jacobian matrix. For any differentiable vector-valued function $f(X):\R^{m\times n}\to\R^{p}$, $\partial f/\partial X\in\R^{p\times m\times n}$ denotes its third-order derivative tensor with respect to the matrix variable $X$, whose $(i,j,l)$th element is $[\partial f/\partial X]_{i,j,l}=\partial[f]_i/\partial[X]_{j,l}$. In addition, we present the chain rule for a matrix variable: 
\begin{lem}
\label{lem1}
For any differentiable functions $g_{1l}:\R^{m\times n}\to\R^{p_l}$, $l=1,\dots,q$, and $g_2:\R^{p_1+\cdots+p_q}\to\R$, it holds that
\[
\aligned
\nabla_{X}\,g_2
\left(
    \begin{bmatrix}
        g_{11}(X)\\
        \vdots\\
        g_{1q}(X)
    \end{bmatrix}
\right)
&=\sum_{l=1}^{q}\frac{\partial g_{1l}(X)}{\partial X}\\
&~~~\bar\times_1
\nabla_{y_l}g_2(y)\Big|_{y=\col(g_{11}(X),\dots,g_{1q}(X))}
\endaligned
\]

\noindent where $y=\col(y_1,\dots,y_q)$ with $y_l\in\R^{p_l}$, $\nabla_{y_l}g_2 \in \R^{p_l}$ denotes the gradient of $g_2$ with respect to $y_l$, and $\partial g_{1l}(X)/\partial X\in\R^{p_l\times m\times n}$ denotes the third-order derivative tensor of $g_{1l}$ with respect to $X$. 
\end{lem}

\begin{proof}
See Appendix \ref{apx1}.
\end{proof}

\section{Problem Formulation}
\label{sec2}
In this section, we first present 
the GNN under consideration, which is
described by a parameterized propagation process over a graph, where all the nodes share a common parameter matrix, and then formulate the centralized learning problem. 
To proceed, we let each node have a local copy of the parameter matrix and formulate the distributed learning problem considered in this paper.

\begin{figure*}[!t]
\centering
\includegraphics[width=0.7\textwidth]{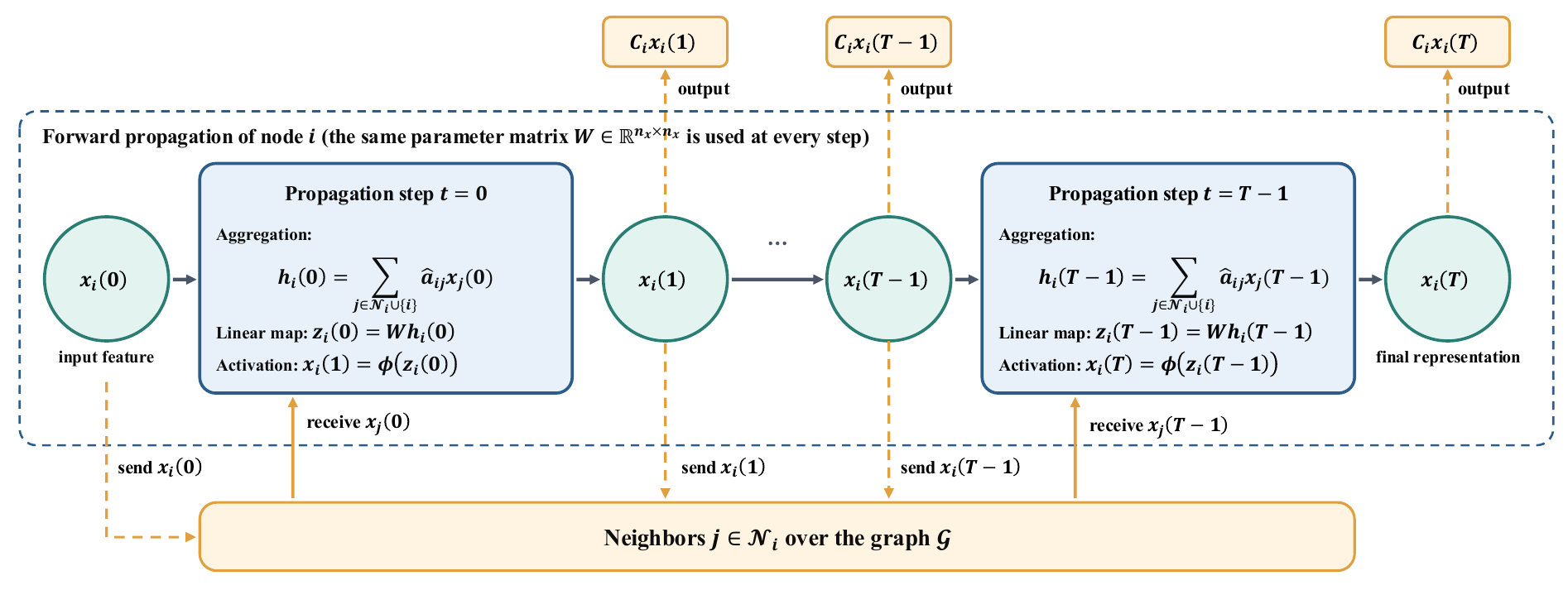}
\caption{The architecture of the GNN.}
\label{fig1}
\end{figure*}

Consider a connected undirected graph $\G=(\Vset,\Eset)$ with a node set $\Vset=\{1,2,\dots,N\}$ and an edge set $\Eset\subseteq\Vset\times\Vset$. Let the graph $\G$ be associated with a nonnegative adjacency matrix $A=[a_{ij}]\in\R^{N\times N}$, which satisfies $A=A^{\top}$ and $a_{ii}=0$, and let $(i,j)\in\Eset$ if and only if $a_{ji}>0$. The neighbor set of the node $i$ is given by $
\mathcal{N}_i=\{j\in\Vset:a_{ij}>0\}$.
Define $\bar A=[\bar a_{ij}]=A+I_N$ and $\bar D=\diag(\bar d_1,\dots,\bar d_N)$, where $\bar d_i=\sum_{j=1}^{N}\bar a_{ij}$. The normalized adjacency matrix is given by $\hat A=\bar D^{-1/2}\bar A\bar D^{-1/2}$.  Clearly, $\hat A$ is symmetric, and its element $\hat a_{ij}$ is positive if $j\in\mathcal N_i\cup\{i\}$ and zero otherwise.
It is worth noticing that $\hat A$ is exactly the normalized adjacency matrix in the GCN \cite{kw:17}. 
Each node $i\in\Vset$ is associated with a representation $x_i(t)\in\R^{n_x}$, where $t=0,1,\dots,T$ denotes the propagation step. In particular, $t$ can correspond to the layer index of the GNN, and $T$ is the depth of the GNN. 
The initial representation $x_i(0)\in\R^{n_x}$ of each node is given, which can 
correspond to the node feature. 
For $t=0,1,\dots,T-1$, the aggregated representation of the node $i$ is described by
\begin{equation}
h_i(t)=\sum_{j\in\mathcal{N}_i\cup\{i\}}\hat a_{ij}x_j(t)
\label{eqa001}
\end{equation}
and then the forward propagation is given by
\begin{equation}
x_i(t+1)=\phi\left(W h_i(t)\right)
\label{eqa002}
\end{equation}
where $\phi$ is an activation function and $W\in\R^{n_x\times n_x}$ is the shared parameter matrix among all nodes. In addition, we consider the activation function to be the ``$\softplus$'' function\footnote{The $\softplus$ function is infinitely differentiable.}. Namely, for $s = [s_1, \cdots, s_{n_x}]^{\top} \in \R^{n_x}$, $\phi(s)$ is given by
\[
\phi(s)=\left[
   \log(1+e^{\beta s_1})/\beta, \dots, \log(1+e^{\beta s_{n_x}})/\beta
\right]^{\top}
\]

\noindent where $\beta>0$ is a prespecified scalar. The output of the node $i$ is given by $y_i(t)=C_i x_i(t)$, where $C_i\in\R^{p_i\times n_x}$. 
By summarizing the above-mentioned developments, the architecture of the considered GNN is illustrated in Fig. \ref{fig1}.

\begin{rem}
    \label{rem1}
The forward propagation \eqref{eqa001} and \eqref{eqa002} is actually a message passing step of the GNN \cite{gsr:17}. 
To be specific, each node first aggregates the representations of its neighbors and itself with the weights $\hat a_{ij}$, and then transforms the aggregated representation with the parameter matrix $W$ and the nonlinear activation function $\phi$. It is worth noticing that the same parameter matrix $W$ is applied 
at all the $T$ propagation steps, which is consistent with the GNNs in, e.g., \cite{sgt:09,ltb:16}. If different parameter matrices are used at different steps as in the standard GCN \cite{kw:17}, the methods and results in this paper can also be applicable, which will be discussed in Section \ref{sec6}. 
\end{rem}

For the node output, the target $y_i^{\mathrm{target}}(t)\in\R^{p_i}$ is given for $t=1,\dots,T$. The purpose of the learning process is to find a parameter matrix $W$ such that the output of every node matches its target as closely as possible for all $t=1,\dots,T$. To this end, we define the centralized loss function:
\begin{equation}
F(W)=\sum_{t=1}^{T}\sum_{i=1}^{N}\|C_i x_i(t)-y_i^{\mathrm{target}}(t)\|_2^2
\label{eqa003}
\end{equation}

\noindent where $x_i(t)$, $t=1,\dots,T$, are generated by the forward propagation \eqref{eqa001} and \eqref{eqa002} from the given initial representations $x_i(0)$, $i\in\Vset$. 
Different from the standard GNNs in, e.g., \cite{gsr:17,sgt:09,ltb:16}, in which only the output at the last propagation step is supervised, the output of each node is supervised at each propagation step in the loss function \eqref{eqa003}.  In addition to the loss function, we introduce a nonempty compact convex constraint set $\Wset\subset\R^{n_x\times n_x}$, which is to ensure the boundedness of $W$. With the loss function \eqref{eqa003} and the constraint set $\Wset$, the centralized learning problem is formulated as the following constrained optimization problem:
\begin{equation}
\label{eqa004}
\min_{W\in\Wset}F(W).
\end{equation}

\noindent Because of the nonlinear activation function $\phi$ and the forward propagation, the loss function $F$ is nonconvex with respect to $W$ in general. Therefore, it may be more appropriate to find a stationary point $W^\star$ of \eqref{eqa004}. To be specific, $W^\star \in \Wset$ is called a stationary point if it satisfies
\begin{equation}
0_{n_x \times n_x} \in\nabla F(W^\star)+N_{\Wset}(W^\star)
\label{eqa005}
\end{equation}

\noindent where $N_{\Wset}(W)=\{G\in\R^{n_x\times n_x}:\langle G,Y-W\rangle_F\leq 0,\ \forall Y\in\Wset\}$ denotes the normal cone of $\Wset$ at $W$.

Solving the centralized learning problem \eqref{eqa004} generally requires a central node that has access to the information of the whole network. 
However, for large-scale networks, such a central node is usually unavailable. This motivates us to solve the learning problem \eqref{eqa004} in a distributed manner. 
Thus, let each node have a local copy of the common parameter matrix and update it through the local computation and the information exchange among neighbors. To be specific, let $W_i\in\R^{n_x\times n_x}$ denote the local copy of the node $i$ and then the forward 
propagation \eqref{eqa002} is replaced by
\begin{equation}
x_i(t+1)=\phi\left(W_i h_i(t)\right).
\label{eqa006}
\end{equation}

\noindent 
In general, the local copies of different nodes are different. 
Thus, these different parameter matrices jointly affect the forward propagation through the aggregation \eqref{eqa001}, and hence the loss function in fact depends on all the local copies. 
For the local copies $W_1,\dots,W_N$, we collect them into a stacked variable $\bm W=\col(W_1,\dots,W_N) \in \R^{N n_x  \times n_x}$. Then, the loss function is described by
\begin{equation}
J(\bm W)=\sum_{t=1}^{T}\sum_{i=1}^{N}\|C_i x_i(t)-y_i^{\mathrm{target}}(t)\|_2^2
\label{eqa007}
\end{equation}

\noindent where $x_i(t)$, $t=1,\dots,T$, are now generated by \eqref{eqa001} and \eqref{eqa006} from the given initial representations $x_i(0)$, $i\in\Vset$. 
In particular, when all the local copies are equal, i.e., $W_1=\cdots=W_N=W$, the forward propagation \eqref{eqa006} reduces to \eqref{eqa002}. Therefore, it follows from \eqref{eqa003} and \eqref{eqa007} that
\begin{equation}
    F(W)=J(\operatorname{col}(W,\dots,W)).
    \label{eqa008}
\end{equation}

\noindent Because $W_1,\dots,W_N$ represent the local copies of the same parameter matrix $W$, they are expected to reach consensus. Therefore, we can formulate the distributed learning problem as a consensus optimization problem in the following form:
\begin{equation}
\aligned
    \min_{\{W_i\}_{i=1}^{N}}\quad
    &J(\bm W)\\
    \mathrm{s.t.}\quad
    &W_i=W_j,\qquad \forall (i,j)\in\mathcal E\\
    &W_i\in\Wset,\qquad \forall i\in\mathcal V.
\endaligned
\label{eqa009}
\end{equation}

\noindent Because the graph is connected, the consensus constraints in \eqref{eqa009} imply $W_1=\cdots=W_N$. Thus, the feasible set of \eqref{eqa009} is $\{\col(W,\dots,W):W\in\Wset\}$, and it follows from \eqref{eqa008} that the consensus optimization problem \eqref{eqa009} is equivalent to the centralized optimization problem \eqref{eqa004}. 

In order to solve the consensus optimization problem \eqref{eqa009}, each node updates its local copy $W_i$ iteratively. To be specific, $k=0,1,2,\dots$ denotes the learning iteration, and $W_i(k)$ and $\bm W(k)=\col(W_1(k),\dots,W_N(k))$ denote the local copy of the node $i$ and the stacked parameter at the learning iteration $k$, respectively. At the beginning of every learning iteration, the representation of each node is reset to the fixed initial value, i.e., $x_i^k(0)=x_i(0)$, $\forall k$, and then the forward propagation is performed for $t=0,1,\dots,T-1$ with the current local copy $W_i(k)$, i.e.,
\begin{equation}
\aligned
h_i^k(t)&=\sum_{j\in\mathcal{N}_i\cup\{i\}}\hat a_{ij}x_j^k(t)\\
x_i^k(t+1)&=\phi\left(W_i(k)h_i^k(t)\right)
\endaligned
\label{eqa010}
\end{equation}

\noindent where $x_i^k(t)$ and $h_i^k(t)$ denote the representation and the aggregated representation of the node $i$ at the propagation step $t$ of the learning iteration $k$, respectively. It is worth noticing that the parameter matrix $W_i(k)$ is fixed during the whole forward propagation process from $t=0$ to $t=T$ in one iteration. Accordingly, define the output error:
\[
e_i^k(t)=C_i x_i^k(t)-y_i^{\mathrm{target}}(t),\qquad t=1,\dots,T.
\]

\noindent Based on the above-mentioned developments, we formulate the problem considered in this paper. 

{\it Problem Statement.} 
The objective is to design a distributed updating algorithm of $W_i(k)$ in the form of
\begin{equation}
W_i(k+1)=\mathcal U\big(W_i(k),\,\mathcal I_i(k),\,\{\mathcal M_{j}(k)\}_{j\in\mathcal N_i}\big),\quad i\in\Vset
\label{eqa011}
\end{equation}

\noindent where $\mathcal U$ is an updating function to be designed for all nodes; $\mathcal I_i(k)$ denotes the local information of the node $i$; and $\mathcal M_j(k)$ denotes the information received from the neighbor $j\in\mathcal N_i$, such that
\begin{enumerate}
    \item [1)] $W_i(k)\in\Wset$ holds for all $i\in\Vset$ and $k\ge0$; 
    \item [2)] the local copies reach consensus, i.e., $\lim_{k\to\infty}(W_i(k)-W_j(k))=0_{n_x \times n_x}$, $\forall i,j\in\Vset$; 
    \item [3)] every cluster point of the average parameter $\bar W(k)=\frac{1}{N}\sum_{i=1}^{N}W_i(k)$ is a stationary point of \eqref{eqa004}.
\end{enumerate}

\begin{rem}
\label{rem2}
It is worth noticing that different from the distributed execution of GNNs in, e.g., \cite{tgp:19,lyd:23}, in which the GNN parameters are learned in a centralized manner and the forward propagation is performed in a distributed way, the proposed problem requires that
both the forward propagation and the learning processes are carried out over the graph in a distributed manner.
In addition, the considered distributed learning problem is closely related to the  consensus optimization in, e.g., \cite{no:09,nop:10,nos:17,dls:16,ss:19}. 
However, the loss function $J(\bm W)$ cannot be decomposed into the sum of local functions each of which only depends on the local copy $W_i$, which will be discussed in detail in the following section. 
Such a decomposable form is a basic assumption of the consensus optimization methods in, e.g., \cite{no:09,nop:10,nos:17,dls:16,ss:19}. Thus, this 
hinders the direct application of them to the distributed learning problem of GNNs and constitutes one of the main difficulties of this paper.
\end{rem}

\section{Distributed Backpropagation for Block Gradient}
\label{sec3}
To solve the distributed learning problem \eqref{eqa009}, we design the updating algorithm \eqref{eqa011} in a gradient-based manner, which requires each node to have the block gradient $\nabla_{W_i}J(\bm W)$ and is commonly-used in the consensus optimization.
Thus, the first step is to obtain $\nabla_{W_i}J(\bm W)$ at each node, which is actually nontrivial. 
To be specific, the loss function \eqref{eqa007} can be expressed in the sum form of $J=\sum_{i=1}^{N}J_i$, where
\[
J_i=\sum_{t=1}^{T}\|C_i x_i(t)-y_i^{\mathrm{target}}(t)\|_2^2
\]

\noindent which, however, depends on all the local copies $W_1,\dots,W_N$ rather than solely on $W_i$ because of the representation aggregation \eqref{eqa001}. Thus, the block gradient of $J$ with respect to $W_i$ satisfies
\[
\nabla_{W_i}J(\bm W)
=\sum_{j=1}^{N}\nabla_{W_i}J_j(\bm W)
\neq \nabla_{W_i}J_i(\bm W)
\]

\noindent which implies that $\nabla_{W_i}J(\bm W)$ cannot be obtained from the information of the node $i$ alone. 
To address this problem, we employ a tensor-based chain rule (see Lemma \ref{lem1}) to derive the distributed calculation method of $\nabla_{W_i}J(\bm W)$, which is in fact a distributed backpropagation of the GNN over the graph $\G$.

To make the derivations clear, we introduce the following notations. At the learning iteration $k$, we denote
\[
z_i^k(t)=W_i(k)h_i^k(t) \in \R^{n_x}.
\]

\noindent For the $\softplus$ function $\phi: \R^{n_x} \to \R^{n_x}$, its Jacobian matrix is given by
\[
D_\phi(s)
=
\frac{\partial \phi(s)}{\partial s}
=
\diag\left(
\frac{1}{1+e^{-\beta s_1}},
\dots,
\frac{1}{1+e^{-\beta s_{n_x}}}
\right)
\]

\noindent based on which, we denote $S_i^k(t)=D_\phi(z_i^k(t))$. In addition, let $\bm x=\col(x_1,\dots,x_N)\in\R^{Nn_x}$ denote the stacked representation, and let $\bm x^k(t)$ and $\bm x(0)$ be denoted in the same way as $\bm x$. Then, the forward propagation \eqref{eqa001} and \eqref{eqa006} can be equivalently given by
\begin{equation}
    \label{eqa012}
\bm x^k(t+1)=f(\bm x^k(t),\bm W(k))
\end{equation}

\noindent where $f: \R^{Nn_x} \times \R^{N n_x  \times n_x} \to \R^{Nn_x}$ is a nonlinear function:
\begin{equation}
    \label{eqa013}
f(\bm x,\bm W)
=\begin{bmatrix}
    f_1(\bm x,\bm W)\\
\vdots\\
f_N(\bm x,\bm W)
\end{bmatrix}
\end{equation}

\noindent where $f_i: \R^{Nn_x} \times \R^{N n_x \times n_x} \to \R^{n_x}$ is 
\[
f_i(\bm x,\bm W)=
\phi \left(W_i\sum_{j\in\mathcal N_{i}\cup\{i\}}
\hat a_{ij}x_j\right).
\]

\noindent Define the instantaneous loss function $\ell_t: \R^{Nn_x} \to \R$ as
\begin{equation}
    \label{eqa014}
\ell_t(\bm x)
=\sum_{i=1}^{N}
\|C_i x_i-y_i^{\mathrm{target}}(t)\|_2^2
\end{equation}

\noindent and then we introduce an auxiliary loss function $V_t(\bm x,\bm W)$, which represents the accumulated instantaneous losses from $t$ to $T$. Specifically, $V_t(\bm x,\bm W)$ is given by
\begin{equation}
\aligned
V_T(\bm x,\bm W)
&=\ell_T(\bm x)\\
V_t(\bm x,\bm W)
&=\ell_t(\bm x)
+V_{t+1}(f(\bm x,\bm W),\bm W), t=T-1,\dots,1.
\endaligned
\label{eqa015}
\end{equation}

\noindent Therefore, $V_t(\bm x,\bm W)$ is regarded as a function of two independent arguments $\bm x$ and $\bm W$. Then, $\nabla_{x_j}V_t(\bm x,\bm W)\in\R^{n_x}$ and $\nabla_{W_i}V_t(\bm x,\bm W)\in\R^{n_x\times n_x}$ denote the partial gradients of $V_t$ with respect to the $j$th block $x_j$ of the first argument and the $i$th block $W_i$ of the second argument, respectively. Clearly, the loss function $J(\bm W)$ can be expressed as
\begin{equation}
    \label{eqa016}
    J(\bm W)
=V_1(f(\bm x(0),\bm W),\bm W).
\end{equation}

\noindent 
Based on these developments, we denote
\begin{equation}
\lambda_i^k(t)
=\nabla_{x_i}V_t(\bm x^k(t),\bm W(k)),
\quad t=1,\dots,T.
\label{eqa017}
\end{equation}

\noindent From \eqref{eqa014} and \eqref{eqa015}, $\lambda_i^k(t)$ at $t=T$ is given by
\begin{equation}
\lambda_i^k(T)
=
2C_i^\top e_i^k(T).
\label{eqa018}
\end{equation}

\noindent For $t=T-1,\dots,1$, we derive the backward calculation of $\lambda_i^k(t)$ as follows. By leveraging \eqref{eqa015}, we can obtain
\begin{equation}
\aligned
\nabla_{x_i}V_t(\bm x,\bm W)
={}&\nabla_{x_i}\ell_t(\bm x)
+\sum_{j=1}^{N}
\left(
\frac{\partial f_j(\bm x,\bm W)}
{\partial x_i}
\right)^\top\\
&\times
\nabla_{x_j}V_{t+1}
(f(\bm x,\bm W),\bm W).
\endaligned
\label{eqa019}
\end{equation}

\noindent From \eqref{eqa014}, we have
\begin{equation}
\nabla_{x_i}\ell_t(\bm x^k(t))
=
2C_i^\top e_i^k(t).
\label{eqa020}
\end{equation}

\noindent Next, it is immediate to obtain
\[
\frac{\partial h_j}{\partial x_i}
=
\hat a_{ji}I_{n_x}
\]

\noindent where $h_j=\sum_{l\in\mathcal N_j\cup\{j\}}\hat a_{jl}x_l$. Therefore, by using the chain rule, we can derive
\begin{equation}
\aligned
\frac{\partial f_j(\bm x^k(t),\bm W(k))}{\partial x_i}
&=
   D_\phi(z_j^k(t))
\frac{\partial \bigl(W_j(k)h_j\bigr)}{\partial h_j}
\frac{\partial h_j}{\partial x_i}\\
&=
S_j^k(t)\,W_j(k)\,\hat a_{ji}I_{n_x}\\
&=
\hat a_{ji}S_j^k(t)W_j(k).
\endaligned
\label{eqa021}
\end{equation}

\noindent By substituting \eqref{eqa020} and \eqref{eqa021} into \eqref{eqa019}, we can arrive at
\[
\aligned
\lambda_i^k(t)
&=2C_i^\top e_i^k(t)\\
&~~~+\sum_{j=1}^{N}
\hat a_{ji}W_j^\top(k)
[S_j^k(t)]^{\top}\\
&~~~~~~\times\nabla_{x_j}V_{t+1}
(f(\bm x^k(t),\bm W(k)),\bm W(k)).
\endaligned
\]

\noindent Because $S_j^k(t)$ is diagonal and $\bm x^k(t+1)=f(\bm x^k(t),\bm W(k))$, we can further derive
\[
\aligned
\lambda_i^k(t)
&=2C_i^\top e_i^k(t)\\
&~~~+\sum_{j=1}^{N}
\hat a_{ji}W_j^\top(k)
S_j^k(t)\nabla_{x_j}V_{t+1}
(\bm x^k(t+1),\bm W(k))
\endaligned
\]

\noindent to which we employ $\lambda_j^k(t+1)=\nabla_{x_j}V_{t+1}(\bm x^k(t+1),\bm W(k))$, $\hat a_{ji}=0$ for $j\notin\mathcal N_i\cup\{i\}$, and $\hat a_{ji}=\hat a_{ij}, \forall i,j$ to arrive at
\begin{equation}
\lambda_i^k(t)
=
2C_i^\top e_i^k(t)
+
\sum_{j\in\mathcal N_i\cup\{i\}}
\hat a_{ij}
W_j^\top(k)
S_j^k(t)
\lambda_j^k(t+1).
\label{eqa022}
\end{equation}

With the above-mentioned developments, we propose the following theorem to obtain the block gradient $\nabla_{W_i}J(\bm W(k))$.

\begin{thm}
\label{thm1}
The block gradient of $J(\bm W(k))$ with respect to $W_i$ can be described by
\begin{equation}
\nabla_{W_i}J(\bm W(k))
=
\sum_{t=0}^{T-1}
S_i^k(t)\lambda_i^k(t+1)
\bigl(h_i^k(t)\bigr)^\top
\label{eqa023}
\end{equation}

\noindent where $\lambda_i^k(t)$ is given by \eqref{eqa018} and \eqref{eqa022}.
\end{thm}

\begin{proof}
Let $\mathcal T_{ji}^k(t)\in\R^{n_x\times n_x\times n_x}$
denote the third-order tensor of partial derivatives of $f_j$
with respect to $W_i$, evaluated at
$(\bm x^k(t),\bm W(k))$, of which the elements can be given by
\begin{equation}
[\mathcal T_{ji}^k(t)]_{r,a,b}
=
\left.\frac{\partial [f_j(\bm x,\bm W)]_r}{\partial [W_i]_{a,b}}\right|_{\substack{\bm x=\bm x^k(t)\\ \bm W=\bm W(k)}}.
\label{eqa024}
\end{equation}

\noindent Since $f_j(\bm x,\bm W)=\phi(W_jh_j)$ only depends on $W_j$, we have
\begin{equation}
    \label{eqa025}
[\mathcal T_{ji}^k(t)]_{r,a,b}=0, \quad j\neq i.
\end{equation}

\noindent For $j=i$, we denote $z_i=W_ih_i$, and then its $r$th element can be given by $[z_i]_r=\sum_{l=1}^{n_x}[W_i]_{r,l}[h_i]_l$. As a result, the $r$th element of $f_i(\bm x,\bm W)$ is $[f_i(\bm x,\bm W)]_r=\log(1+e^{\beta[z_i]_r})/\beta$. Hence, by using the chain rule, we have
\begin{equation}
\frac{\partial [f_i(\bm x,\bm W)]_r}{\partial [W_i]_{a,b}}
=
\frac{1}{1+e^{-\beta[z_i]_r}}\,
\frac{\partial [z_i]_r}{\partial [W_i]_{a,b}}.
\label{eqa026}
\end{equation}

\noindent Because of $[z_i]_r=\sum_{l=1}^{n_x}[W_i]_{r,l}[h_i]_l$, we can further derive
\begin{equation}
\frac{\partial [z_i]_r}{\partial [W_i]_{a,b}}
=
\frac{\partial}{\partial [W_i]_{a,b}}\sum_{l=1}^{n_x}[W_i]_{r,l}[h_i]_l
=
\left\{
\aligned
&[h_i]_b, & r&=a\\
&0, & r&\neq a.
\endaligned
\right.
\label{eqa027}
\end{equation}

\noindent Then, by combining \eqref{eqa024}, \eqref{eqa026}, and \eqref{eqa027}, we obtain
\begin{equation}
[\mathcal T_{ii}^k(t)]_{r,a,b}
=
\left\{
\aligned
&\Ds\frac{[h_i^k(t)]_b}{1+e^{-\beta[z_i^k(t)]_r}},
& r&=a\\
&0, & r&\neq a.
\endaligned
\right.
\label{eqa028}
\end{equation}

\noindent From the definition of $S_i^k(t)$, $[S_i^k(t)]_{r,r}=1/(1+e^{-\beta[z_i^k(t)]_r})$ holds. In addition, because $S_i^k(t)$ is diagonal, $[S_i^k(t)]_{r,a}=0$ holds for $r\neq a$. Thus, \eqref{eqa028} can be equivalently described by
\begin{equation}
    \label{eqa029}
[\mathcal T_{ii}^k(t)]_{r,a,b}=[S_i^k(t)]_{r,a}[h_i^k(t)]_b.
\end{equation}

\noindent By combining \eqref{eqa025} and \eqref{eqa029}, we can conclude
\begin{equation}
[\mathcal T_{ji}^k(t)]_{r,a,b}
=
\left\{
\aligned
&[S_i^k(t)]_{r,a}[h_i^k(t)]_b,
&j&=i\\
&0, &j&\ne i.
\endaligned
\right.
\label{eqa030}
\end{equation}

\noindent Then, for any $v\in\R^{n_x}$, it follows
\[
\aligned
[\mathcal T_{ii}^k(t)\bar\times_1 v]_{a,b}
&=\sum_{r=1}^{n_x}[S_i^k(t)]_{r,a}[h_i^k(t)]_b[v]_r\\
& =[h_i^k(t)]_b \sum_{r=1}^{n_x}[S_i^k(t)]_{r,a}[v]_r
\endaligned
\]

\noindent to which we substitute the symmetry of $S_i^k(t)$ to have
\[
[\mathcal T_{ii}^k(t)\bar\times_1 v]_{a,b}
=[h_i^k(t)]_b\sum_{r=1}^{n_x}[S_i^k(t)]_{a,r}[v]_r
\]

\noindent where $\sum_{r=1}^{n_x}[S_i^k(t)]_{a,r}[v]_r$ is exactly equal to $[S_i^k(t)v]_a$. Thus, we can obtain
\begin{equation}
[\mathcal T_{ii}^k(t)\bar\times_1 v]_{a,b}
=\bigl[S_i^k(t)v\bigr]_a\bigl[h_i^k(t)\bigr]_b
\label{eqa031}
\end{equation}

\noindent which is exactly the element on the $a$th row and the $b$th column of $S_i^k(t)v\bigl(h_i^k(t)\bigr)^{\top}$.  Therefore, from \eqref{eqa030} and \eqref{eqa031}, we obtain
\begin{equation}
\mathcal T_{ji}^k(t)\bar\times_1 v
=
\left\{
\aligned
&S_i^k(t)v\bigl(h_i^k(t)\bigr)^\top,
&j&=i\\
&0_{n_x\times n_x}, &j&\ne i.
\endaligned
\right.
\label{eqa032}
\end{equation}

\noindent From \eqref{eqa016}, $J(\bm W)=V_1(f(\bm x(0),\bm W),\bm W)$ depends on $W_i$ in two ways. One is through the first argument $f(\bm x(0),\bm W)$ and the other is through the second argument $\bm W$ directly. 
In view of \eqref{eqa013} and by applying the results of Lemma \ref{lem1} to $V_1(f(\bm x(0),\bm W),\bm W)$, we can arrive at
\begin{equation}
\aligned
\nabla_{W_i}J(\bm W)
={}&\sum_{j=1}^{N}
\frac{\partial f_j(\bm x(0),\bm W)}{\partial W_i}
\\
&\qquad \bar\times_1 \nabla_{x_j}V_1\bigl(f(\bm x(0),\bm W),\bm W\bigr)\\
&+\left.\nabla_{W_i}V_1(\bm x,\bm W)\right|_{\bm x=f(\bm x(0),\bm W)}
\endaligned
\label{eqa033}
\end{equation}

\noindent By substituting $\bm W=\bm W(k)$, $f(\bm x(0),\bm W(k))=\bm x^k(1)$, and $\bm x^k(0)=\bm x(0)$ into \eqref{eqa033}, we can obtain
\[
\aligned
\nabla_{W_i}J(\bm W(k))
={}&\sum_{j=1}^{N}
\frac{\partial f_j(\bm x^k(0),\bm W(k))}{\partial W_i}
\\
&\qquad \bar\times_1 \nabla_{x_j}V_1\bigl(\bm x^k(1),\bm W(k)\bigr)\\
&+\nabla_{W_i}V_1(\bm x^k(1),\bm W(k))
\endaligned
\]

\noindent to which we substitute $\partial f_j(\bm x^k(0),\bm W(k))/\partial W_i=\mathcal T_{ji}^k(0)$, $\nabla_{x_j}V_1(\bm x^k(1),\bm W(k))=\lambda_j^k(1)$, and \eqref{eqa032} to derive
\begin{equation}
\aligned
\nabla_{W_i}J(\bm W(k))
&=
\sum_{j=1}^{N} \mathcal T_{ji}^k(0)
\bar\times_1\lambda_j^k(1)\\
&\quad+
\nabla_{W_i}V_1(\bm x^k(1),\bm W(k))\\
&=
S_i^k(0)\lambda_i^k(1)
\bigl(h_i^k(0)\bigr)^\top\\
&\quad+
\nabla_{W_i}V_1(\bm x^k(1),\bm W(k)).
\endaligned
\label{eqa034}
\end{equation}

\noindent Thus, we are to calculate $\nabla_{W_i}V_1(\bm x^k(1),\bm W(k))$. To this end, we leverage \eqref{eqa015} to obtain
\[
V_t(\bm x,\bm W)=\ell_t(\bm x)+V_{t+1}(f(\bm x,\bm W),\bm W).
\]

\noindent Thus, $V_t(\bm x,\bm W)$ depends on $W_i$ through $V_{t+1}(f(\bm x,\bm W),\bm W)$. By applying the same analysis steps as in \eqref{eqa033}, we can obtain
\begin{equation}
\aligned
\nabla_{W_i}V_t(\bm x,\bm W)
={}&\sum_{j=1}^{N}
\frac{\partial f_j(\bm x,\bm W)}{\partial W_i}
\\
&\qquad \bar\times_1 \nabla_{x_j}V_{t+1}\bigl(f(\bm x,\bm W),\bm W\bigr)\\
&+\left.\nabla_{W_i}V_{t+1}(\bm x',\bm W)\right|_{\bm x'=f(\bm x,\bm W)}.
\endaligned
\label{eqa035}
\end{equation}

\noindent By using $\bm x=\bm x^k(t)$, $\bm W=\bm W(k)$, and $f(\bm x^k(t),\bm W(k))=\bm x^k(t+1)$ to \eqref{eqa035}, we can obtain
\[
\aligned
\nabla_{W_i}V_t(\bm x^k(t),\bm W(k))
={}&\sum_{j=1}^{N}
\frac{\partial f_j(\bm x^k(t),\bm W(k))}{\partial W_i}
\\
&\quad \bar\times_1 \nabla_{x_j}V_{t+1}\bigl(\bm x^k(t+1),\bm W(k)\bigr)\\
&+\nabla_{W_i}V_{t+1}(\bm x^k(t+1),\bm W(k))
\endaligned
\]

\noindent to which we substitute $\partial f_j(\bm x^k(t),\bm W(k))/\partial W_i=\mathcal T_{ji}^k(t)$, $\nabla_{x_j}V_{t+1}(\bm x^k(t+1),\bm W(k))=\lambda_j^k(t+1)$, and \eqref{eqa032} to derive
\begin{equation}
\aligned
\nabla_{W_i}V_t(\bm x^k(t),\bm W(k))&=S_i^k(t)\lambda_i^k(t+1)\bigl(h_i^k(t)\bigr)^\top\\
&~~~+\nabla_{W_i}V_{t+1}(\bm x^k(t+1),\bm W(k)).
\endaligned
\label{eqa036}
\end{equation}

\noindent Moreover, by repeatedly using  \eqref{eqa036} for $t=1,\dots,T-1$ on \eqref{eqa034}, we can obtain
\[
\aligned
\nabla_{W_i}J(\bm W(k))
&=\sum_{t=0}^{T-1}S_i^k(t)\lambda_i^k(t+1)\bigl(h_i^k(t)\bigr)^\top\\
&~~~+\nabla_{W_i}V_T(\bm x^k(T),\bm W(k)).
\endaligned
\]

\noindent Since $V_T(\bm x,\bm W)=\ell_T(\bm x)$ does not depend on $\bm W$, we have
\[
\nabla_{W_i}V_T(\bm x^k(T),\bm W(k))=0_{n_x\times n_x}.
\]

\noindent Therefore, we can obtain \eqref{eqa023} and complete the proof.
\end{proof}

\begin{rem}
    \label{rem3}
It is worth noticing that both the forward propagation \eqref{eqa010} and the backward gradient calculation \eqref{eqa018}, \eqref{eqa022}, and \eqref{eqa023} can be implemented in a distributed manner. To be specific, in the forward process, for $t=0,1,\dots,T-1$, the node $i$ collects $x_j^k(t)$ from its neighbors $j\in\mathcal N_i$, computes $h_i^k(t)$, $z_i^k(t)$, $S_i^k(t)$, and $x_i^k(t+1)$, and stores $h_i^k(t)$ and $S_i^k(t)$ locally. In the backward process, the node $i$ first computes $\lambda_i^k(T)$ from \eqref{eqa018} by using its own output error $e_i^k(T)$. Then, for $t=T-1,\dots,1$, each node $j$ computes $W_j^\top(k)S_j^k(t)\lambda_j^k(t+1)$ and sends it to its neighbors, so that the node $i$ can obtain $\lambda_i^k(t)$ from \eqref{eqa022} by using the received 
$\{W_j^\top(k)S_j^k(t)\lambda_j^k(t+1)\}_{j \in \mathcal N_i}$, its own $W_i^\top(k)S_i^k(t)\lambda_i^k(t+1)$, and $e_i^k(t)$. 
Finally, by using the stored $h_i^k(t)$ and $S_i^k(t)$ together with the computed $\lambda_i^k(t+1)$, $t=0,1,\dots,T-1$, the node $i$ can obtain the block gradient $\nabla_{W_i}J(\bm W(k))$ from \eqref{eqa023}. In the whole process, the node $i$ only uses its local information and the information received from its neighbors. Therefore, although $\nabla_{W_i}J(\bm W(k))$ depends on all the local copies, it can be calculated  without a central node, which addresses the main difficulty of this paper. 
In other words, \eqref{eqa018}, \eqref{eqa022}, and \eqref{eqa023} constitute a distributed backpropagation of the GNN over the graph $\G$.
\end{rem}

\begin{rem}
    \label{rem4}
It is worth noticing that the distributed backpropagation has also been considered in \cite{ssdl:21,ozcvss:24}. In \cite{ssdl:21}, no explicit formulation of the distributed backpropagation is given. In \cite{ozcvss:24}, the distributed backpropagation is only derived for the GNNs with the loss function on the last propagation step. Thus, they cannot be directly applied to the considered distributed learning problem, where the output is supervised at every propagation step. 
To the best of our knowledge, this is the first time that the exact block gradient is obtained in a distributed manner for such a GNN with the loss function on the outputs at every propagation step. 
In particular, we use a tensor-based chain rule for the matrix variables to derive the distributed backpropagation method. 
In addition, the proposed backpropagation  is only applicable to undirected graphs. To be specific, based on \eqref{eqa021}, the coefficient of $\nabla_{x_j}V_{t+1}$ in \eqref{eqa019} is $\hat a_{ji}$, which implies that $\lambda_i^k(t)$ is determined by the information of the nodes $j$ that receive $x_i^k(t)$ from the node $i$ in the forward process. Hence, the information in the backward process is required to flow along the links of $\G$ in the direction opposite to that in the forward process. 
Such a requirement can only be satisfied by the undirected graph $\G$.
\end{rem}

For the subsequent design and analysis, we denote the block gradient $\nabla_{W_i}J(\bm W)$ as
\begin{equation}
g_i(\bm W)=\nabla_{W_i}J(\bm W)
\label{eqa037}
\end{equation}

\noindent and stack them as $\bm g(\bm W)=\col\bigl(g_1(\bm W),\dots,g_N(\bm W)\bigr)$. From \eqref{eqa008}, by using the chain rule, we can obtain
\begin{equation}
\aligned
\nabla F(W)
&=\sum_{i=1}^{N}\nabla_{W_i}
J\bigl(\col(W,\dots,W)\bigr)\\
&=\sum_{i=1}^{N}
g_i\bigl(\col(W,\dots,W)\bigr)
\endaligned
\label{eqa038}
\end{equation}

\noindent which implies that $\nabla F(W)/N$ is the average of the block gradients $g_i$ at the consensus point $\col(W,\dots,W)$. In addition, define $\Omega=\{\col(W_1,\dots,W_N):W_i\in\Wset,\ i\in\Vset\}$. We next establish the Lipschitz continuity of the stacked block gradient $\bm g(\bm W)$ and the gradient of $F(W)$ in the following lemma.

\begin{lem}
\label{lem2}
There exists a constant $L>0$ such that
\begin{equation}
\|\bm g(\bm U)-\bm g(\bm V)\|_F
\leq L\|\bm U-\bm V\|_F
\label{eqa039}
\end{equation}

\noindent holds for any $\bm U,\bm V\in\Omega$. In addition,
\begin{equation}
\|\nabla F(U)-\nabla F(V)\|_F
\leq NL\|U-V\|_F
\label{eqa040}
\end{equation}

\noindent holds for any $U,V\in\Wset$.
\end{lem}
\begin{proof}
    See Appendix \ref{apx2}.
\end{proof}

\section{Consensus-Based Distributed Learning Algorithm}
\label{sec4}

\begin{algorithm}[t]
\caption{Consensus-Based Distributed Learning (for the node $i$)}
\label{alg:proposed}
\begin{algorithmic}[1]
\REQUIRE $\{\hat a_{ij}\}_{j\in\mathcal N_i\cup\{i\}}$, $\{b_{ij}\}_{j\in\mathcal N_i\cup\{i\}}$, $\{y_i^{\mathrm{target}}(t)\}_{t=1}^{T}$, $C_i$, $x_i(0)$, $W_i(0)\in\Wset$, $\alpha$, $\beta$, and $T$
\FOR{$k=0,1,2,\dots$}
\STATE Reset $x_i^{k}(0)=x_i(0)$
\FOR{$t=0,1,\dots,T-1$}
\STATE Exchange $x_i^{k}(t)$ with neighbors and then calculate $h_i^{k}(t)$ according to \eqref{eqa010}
\STATE Calculate $z_i^{k}(t)=W_i(k)h_i^{k}(t)$, $S_i^k(t)=D_\phi(z_i^{k}(t))$, and $x_i^{k}(t+1)=\phi(z_i^{k}(t))$
\ENDFOR
\STATE Calculate $e_i^{k}(t)=C_i x_i^{k}(t)-y_i^{\mathrm{target}}(t)$, $t=1,\dots,T$
\STATE Calculate $\lambda_i^{k}(T)$ according to \eqref{eqa018}
\FOR{$t=T-1,T-2,\dots,1$}
\STATE Exchange $W_i^\top(k)S_i^{k}(t)\lambda_i^{k}(t+1)$ with neighbors and calculate $\lambda_i^{k}(t)$ according to \eqref{eqa022}
\ENDFOR
\STATE Calculate $g_i(\bm W(k))$ according to \eqref{eqa023} and \eqref{eqa037}
\IF{$k=0$}
\STATE Set $Z_i(0)=g_i(\bm W(0))$
\ELSE
\STATE Exchange $Z_i(k-1)$ with neighbors and use the stored $g_i(\bm W(k-1))$ to calculate $Z_i(k)$ according to \eqref{eqa048}
\ENDIF
\STATE Calculate $\tilde W_i(k)$ according to \eqref{eqa046}
\STATE Exchange $\tilde W_i(k)$ with neighbors and calculate $W_i(k+1)$ according to \eqref{eqa047}
\ENDFOR
\end{algorithmic}
\end{algorithm}

After obtaining the block gradient $g_i(\bm W)$, we are to develop the distributed updating algorithm in the form of \eqref{eqa011} to solve the consensus optimization problem \eqref{eqa009}.
It is worth noticing that, based on \eqref{eqa038}, $\nabla F(W)/N$ is the average of the block gradients $g_i(\bm W)$, $i\in\Vset$ when the local parameter copies $W_i, i\in\Vset$ achieve the consensus at $W$. However, the gradient average generally cannot be obtained by each node. To address this problem, we adopt a gradient-tracking technique (see, e.g., \cite{psxn:21,dls:16}), in which each node is associated with an auxiliary variable $Z_i(k) \in \R^{n_x \times n_x}$ that tracks this average. 
Then, each node updates its local parameter copy $W_i(k)$ along the negative direction of the auxiliary variable and projects it onto the constraint set $\Wset$, where the projected parameter is denoted by $\tilde W_i(k)$. Finally, each node takes a weighted average of $\tilde W_j(k), j \in \mathcal{N}_i \cup \{i\}$ of its neighbors and itself to achieve the consensus.

To this end, let $B=[b_{ij}]\in\R^{N\times N}$ be a nonnegative mixing matrix compatible with the graph $\G$, i.e., $b_{ij}>0$ if $j\in\mathcal N_i\cup\{i\}$ and $b_{ij}=0$ otherwise. 
Thus, the weighted average with the weights given by the $i$th row of $B$ can be carried out by the node $i$ using only the information of its neighbors.
In addition, $B$ is required to be symmetric and doubly stochastic, i.e.,
\begin{equation}
B=B^\top,\qquad
B\mathbf 1_N=\mathbf 1_N,\qquad
\mathbf 1_N^\top B=\mathbf 1_N^\top.
\label{eqa041}
\end{equation}

\noindent Since the graph $\G$ is connected and $b_{ii}>0$ holds for all $i\in\Vset$, it follows that (see, e.g., \cite{xb:04})
\begin{equation}
\rho
=
\left\|
B-\frac{1}{N}\mathbf 1_N\mathbf 1_N^\top
\right\|_2
<1.
\label{eqa042}
\end{equation}

\noindent In addition, we define the following projection onto $\Wset$:
\begin{equation}
\Pi_{\Wset}(X)
=
\arg\min_{Y\in\Wset}
\|Y-X\|_F.
\label{eqa043}
\end{equation}

\noindent Since $\Wset$ is nonempty, compact, and convex, the properties of $\Pi_{\Wset}$ can be summarized in the following lemma.
\begin{lem}
\label{lem3}
The following three statements hold:
\begin{enumerate}
    \item [1)] For any $X\in\R^{n_x\times n_x}$, the minimizer in \eqref{eqa043} exists and is unique, and hence $\Pi_{\Wset}(X)$ is well defined;
    \item [2)] $Y=\Pi_{\Wset}(X)$ holds if and only if $Y\in\Wset$ and
    \begin{equation}
    \langle X-Y,\,U-Y\rangle_F\leq 0,\quad \forall U\in\Wset
    \label{eqa044}
    \end{equation}
    namely, $X-\Pi_{\Wset}(X)\in N_{\Wset}(\Pi_{\Wset}(X))$;
    \item [3)] $\Pi_{\Wset}$ is nonexpansive, i.e.,
    \begin{equation}
    \|\Pi_{\Wset}(X)-\Pi_{\Wset}(Y)\|_F\leq\|X-Y\|_F, \forall X,Y\in\R^{n_x\times n_x}.
    \label{eqa045}
    \end{equation}
\end{enumerate}
\end{lem}

\begin{proof}
    See \cite[Proposition 1.1.4]{b:16}.
\end{proof}

\begin{figure*}[!t]
\centering
\includegraphics[width=0.7\textwidth]{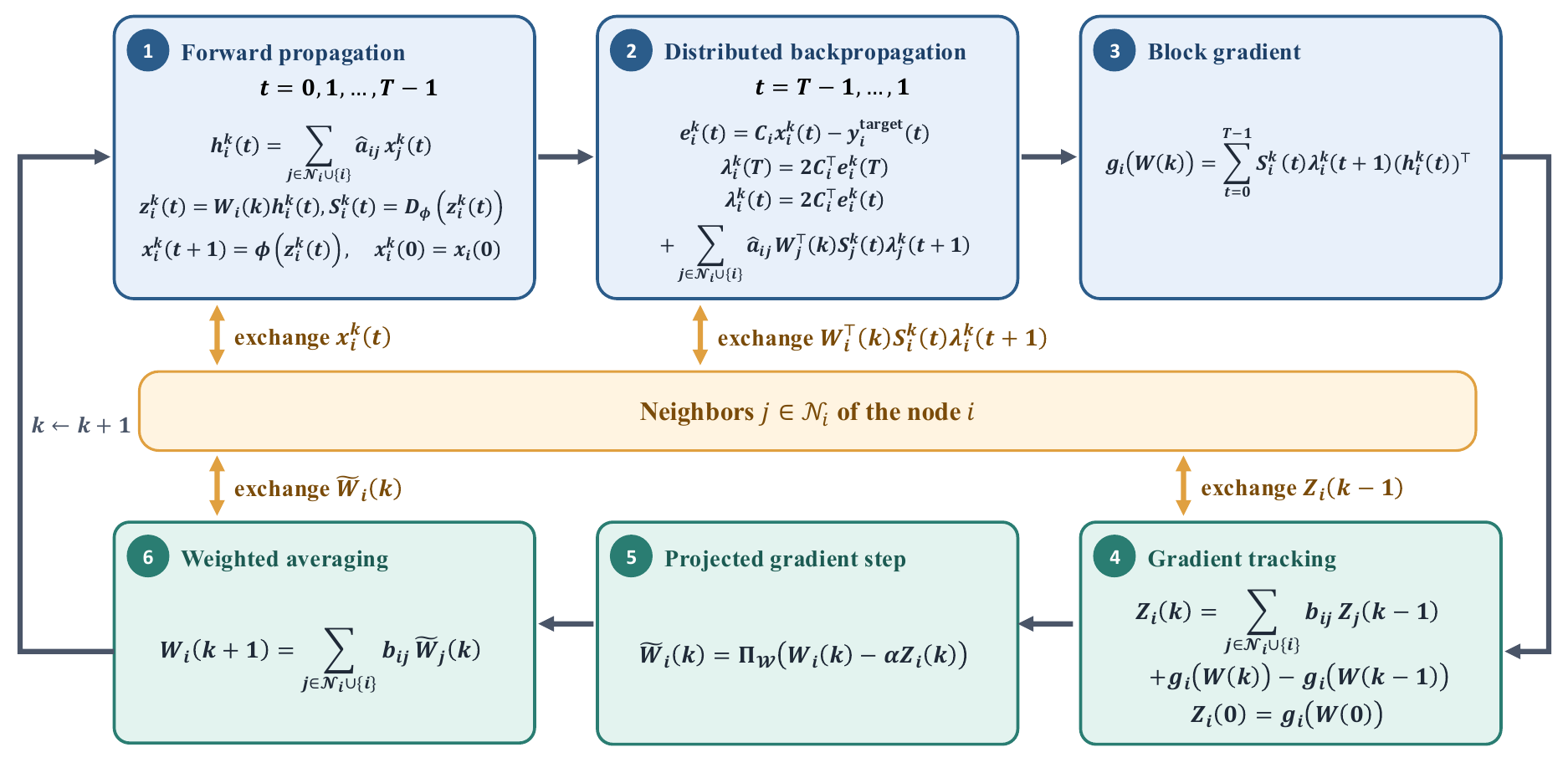}
\caption{The structure of the consensus-based distributed learning algorithm at the node $i$.}
\label{fig2}
\end{figure*}

Based on these developments, we propose the consensus-based distributed learning algorithm as follows. Each node $i$ has an auxiliary variable $Z_i(k)\in\R^{n_x\times n_x}$ which is to track the gradient average $\frac{1}{N}\sum_{j=1}^{N}g_j(\bm W(k))$. At each learning iteration $k$, the node $i$ first updates its $W_i(k)$ along the negative direction of $Z_i(k)$ and projects it onto $\Wset$, i.e.,
\begin{equation}
\tilde W_i(k)
=
\Pi_{\Wset}
\left(
W_i(k)-\alpha Z_i(k)
\right)
\label{eqa046}
\end{equation}

\noindent
where $\alpha>0$ is a constant stepsize. With the result 1) of Lemma \ref{lem3}, $\tilde W_i(k)$ is well defined and belongs to $\Wset$. Then, the node $i$ takes the weighted average of $\tilde W_j(k), j\in\mathcal N_i\cup\{i\}$, which can be described by
\begin{equation}
W_i(k+1)
=
\sum_{j\in\mathcal N_i\cup\{i\}}
b_{ij}\tilde W_j(k)
\label{eqa047}
\end{equation}

\noindent where the weight $b_{ij}$ is  given by the $i$th row of $B$. 
After obtaining $W_i(k+1)$, the forward propagation \eqref{eqa010} and the backward gradient calculation \eqref{eqa018}, \eqref{eqa022}, and \eqref{eqa023} can be performed to obtain $g_i(\bm W(k+1))=\nabla_{W_i}J(\bm W(k+1))$. Finally, the auxiliary variable is updated in the form of
\begin{equation}
\aligned
Z_i(k+1)
={}&
\sum_{j\in\mathcal N_i\cup\{i\}}
b_{ij}Z_j(k)
\\
&+
g_i(\bm W(k+1))
-
g_i(\bm W(k))
\endaligned
\label{eqa048}
\end{equation}

\noindent with the initial condition given by
\begin{equation}
Z_i(0)
=
g_i(\bm W(0))
\label{eqa049}
\end{equation}

\noindent where $W_i(0)\in\Wset$ is the initial local parameter copy. For clarity, the consensus-based distributed learning algorithm is summarized in Algorithm~\ref{alg:proposed} and its overall structure  is illustrated in Fig.~\ref{fig2}.

\begin{rem}
    \label{rem5}
It is worth noticing that in Algorithm \ref{alg:proposed}, each node only leverages its local information and the information received from its neighbors. Specifically, the local information $\mathcal I_i(k)$ consists of the local data $x_i(0)$, $C_i$, and $\{y_i^{\mathrm{target}}(t)\}_{t=1}^{T}$, the coefficients $\{\hat a_{ij}\}_{j\in\mathcal N_i\cup\{i\}}$ and $\{b_{ij}\}_{j\in\mathcal N_i\cup\{i\}}$, the stepsize $\alpha$, the scalar $\beta$, the integer $T$, the quantities $x_i^k(t)$, $h_i^k(t)$, $z_i^k(t)$, $S_i^k(t)$, $e_i^k(t)$, $\lambda_i^k(t)$, $g_i(\bm W(k))$, and $Z_i(k)$ computed by the node $i$. The information $\mathcal M_j(k)$ received from the neighbors $j\in\mathcal N_i$ consists of the representations $x_j^k(t)$, $t=0,\dots,T-1$, the quantities $W_j^\top(k)S_j^k(t)\lambda_j^k(t+1)$, $t=1,\dots,T-1$, the auxiliary variable $Z_j(k-1)$, and the projected parameter $\tilde W_j(k)$. Therefore, Algorithm~\ref{alg:proposed} is of the distributed form \eqref{eqa011} and can be carried out by all the nodes in parallel.
\end{rem}

\section{Convergence Analysis}
\label{sec5}

In this section, we are to analyze the convergence of the proposed distributed learning algorithm. To this end, 
we revisit the average parameter $\bar W(k)=\frac{1}{N}\sum_{i=1}^{N}W_i(k)$ defined in {\it Problem Statement} and define the average auxiliary variable as $\bar Z(k)=\frac{1}{N}\sum_{i=1}^{N}Z_i(k)$. In addition, we denote the projected update as $\Delta_i(k)=\tilde W_i(k)-W_i(k)$. For the sake of the subsequent analysis, we introduce the following scalars to quantify the parameter disagreement, the auxiliary variable disagreement, and the projected update, respectively:
\begin{equation}
\aligned
a_k
&=
\sum_{i=1}^{N}
\|W_i(k)-\bar W(k)\|_F^2, ~
b_k
=
\sum_{i=1}^{N}
\|Z_i(k)-\bar Z(k)\|_F^2
\\
s_k
&=
\sum_{i=1}^{N}
\|\Delta_i(k)\|_F^2.
\endaligned
\label{eqa050}
\end{equation}

\noindent The idea of the convergence analysis is as follows. We are to show that $a_k$, $b_k$, and $s_k$ all converge to zero, and then leverage them to establish the properties of the average parameter $\bar W(k)$. To this end, we first establish the feasibility of the local parameter copies in the following lemma.

\begin{lem}
\label{lem4}
For all $i\in\Vset$ and $k\ge0$, $W_i(k)\in\Wset$, $\tilde W_i(k)\in\Wset$, and $\bar W(k)\in\Wset$ hold. In addition, $\bm W(k)\in\Omega$ and $\col(\bar W(k),\dots,\bar W(k))\in\Omega$ hold for all $k\ge0$.
\end{lem}

\begin{proof}
    See Appendix \ref{apx3}.
\end{proof}

With Lemma \ref{lem4}, the Lipschitz continuity results of Lemma \ref{lem2} are applicable to $\bm W(k)$, $\col(\bar W(k),\dots,\bar W(k))$, and $\bar W(k)$ for all $k\ge0$. Then, we establish the basic property of the auxiliary variables $\bar Z(k)$ and $Z_i(k)$ in the following lemma.

\begin{lem}
\label{lem5}
For every $k\ge0$, $\bar Z(k)$ satisfies
\begin{equation}
\bar Z(k)
=
\frac{1}{N}
\sum_{i=1}^{N}
g_i(\bm W(k)).
\label{eqa051}
\end{equation}

\noindent
Moreover, it follows
\begin{equation}
\sum_{i=1}^{N}
\left\|
Z_i(k)-\frac{1}{N} \nabla F(\bar W(k))
\right\|_F^2
\leq
b_k+L^2a_k.
\label{eqa052}
\end{equation}
\end{lem}

\begin{proof}
    See Appendix \ref{apx4}.
\end{proof}

To proceed, we propose the following lemma to establish a descent inequality of the loss function $F$ along the average parameter $\bar W(k)$.

\begin{lem}
\label{lem6}
If $0<\alpha\leq\frac{1}{2L}$ holds, then 
\begin{equation}
\aligned
F(\bar W(k+1))
\leq&
F(\bar W(k))
-\frac{1}{4\alpha}s_k
+
\frac{\alpha L^2}{2}a_k
+
\frac{\alpha}{2}b_k.
\endaligned
\label{eqa053}
\end{equation}
\end{lem}

\begin{proof}
    See Appendix \ref{apx5}.
\end{proof}

To further analyze the disagreements of the parameter and the auxiliary variable, we denote
\[
q=
\frac{1+\rho^2}{2}, ~
\delta
=\frac{1-\rho^2}{2},~
c_x=
\frac{\rho^2(1+\rho^2)}
{1-\rho^2}, ~
c_g
=
\frac{1+\rho^2}
{1-\rho^2}.
\]

\noindent Based on these notations, we propose the following lemma.

\begin{lem}
\label{lem7}
For all $k\ge0$, the parameter disagreement $a_k$ and the auxiliary variable disagreement $b_k$ satisfy
\begin{align}
a_{k+1}-a_k
&\leq
-\delta a_k+c_xs_k
\label{eqa054}
\\
b_{k+1}-b_k
&\leq
-\delta b_k+c_a a_k+c_d s_k
\label{eqa055}
\end{align}
where $c_a=8c_gL^2$ and $c_d=2c_gL^2$.
\end{lem}

\begin{proof}
    See Appendix \ref{apx6}.
\end{proof}

Lemmas \ref{lem4}--\ref{lem7} provide the tools to show that $a_k$, $b_k$, and $s_k$ converge to zero. It remains to measure how far the average parameter $\bar W(k)$ is from a stationary point of \eqref{eqa004}. 
Since the stationary condition \eqref{eqa005} is not a quantitative criterion, it is not convenient to use directly. To address this problem, we introduce the projected-gradient mapping:
\begin{equation}
\Gamma(W)
=
W-
\Pi_{\Wset}
\bigl(
W-\nabla F(W)
\bigr)
\label{eqa056}
\end{equation}

\noindent whose norm can serve as a measure of stationarity. Thus, we propose the following lemma.

\begin{lem}
\label{lem8}
$\Gamma(W)=0_{n_x \times n_x}$ holds if and only if $W$ is a stationary point of the constrained optimization problem \eqref{eqa004}, namely, $W \in \Wset$ and it satisfies \eqref{eqa005}.
\end{lem}

\begin{proof}
    See Appendix \ref{apx7}.
\end{proof}

Based on the results of Lemmas \ref{lem2}--\ref{lem8}, we can present the main convergence result in the following theorem.

\begin{thm}
    \label{thm2}
If Algorithm \ref{alg:proposed} is applied with a constant stepsize $\alpha$ satisfying
\begin{equation}
0<\alpha
\leq
\min
\left\{
\frac{1}{2L},
\frac{1}
{\sqrt{8(\gamma_a c_x+\gamma_b c_d)}}
\right\}
\label{eqa057}
\end{equation}
where $\gamma_a=\frac{\delta L^2+2c_a}{\delta^2}$ and $\gamma_b=\frac{1}{\delta}$, then the following four results hold:

\begin{enumerate}
\item
For every $i\in\Vset$ and every $k\ge0$, $W_i(k)\in\Wset$ holds;

\item
The local parameter copies achieve consensus, i.e.,
\begin{equation}
\lim_{k\to\infty}
(W_i(k)- W_j(k))
=
0_{n_x \times n_x}, \quad \forall i,j\in\Vset;
\label{eqa058}
\end{equation}

\item The projected-gradient mapping at the average parameter asymptotically approaches $0_{n_x \times n_x}$, i.e.,
\begin{equation}
\lim_{k\to\infty}
\Gamma(\bar W(k))
=
0_{n_x \times n_x};
\label{eqa059}
\end{equation}

\item
Every cluster point $W^\star$ of $\{\bar W(k)\}$ is a stationary point of the constrained optimization problem \eqref{eqa004}.
\end{enumerate}
\end{thm}

\begin{proof}
The result 1) of Theorem \ref{thm2} directly follows from Lemma \ref{lem4}. Since $F$ is continuous and $\Wset$ is compact, we define $F_{\inf}=\min_{W\in\Wset}F(W)$, which is finite. For the sake of the subsequent analysis, we consider the Lyapunov-like function:
\begin{equation}
\Phi_k
=
F(\bar W(k))-F_{\inf}
+
\alpha\gamma_a a_k
+ \alpha\gamma_b b_k.
\label{eqa060}
\end{equation}
Since $\bar W(k)\in\Wset$ by Lemma \ref{lem4}, we have $\Phi_k\ge0$. By using \eqref{eqa053}, \eqref{eqa054}, and \eqref{eqa055}, we can obtain
\[
\aligned
\Phi_{k+1}-\Phi_k
\leq&
-\frac{1}{4\alpha }s_k
+
\frac{\alpha L^2}{2}a_k
+
\frac{\alpha}{2}b_k
\\
&+
\alpha\gamma_a
(-\delta a_k+c_xs_k)
\\
&+
\alpha\gamma_b
(-\delta b_k+c_a a_k+c_ds_k).
\endaligned
\]

\noindent 
By collecting the coefficients of $s_k$, $a_k$, and $b_k$, we can derive
\begin{equation}
\aligned
\Phi_{k+1}-\Phi_k
\leq
&
-
\left[
\frac{1}{4\alpha}
-
\alpha(\gamma_a c_x+\gamma_b c_d)
\right]s_k
\\
&+
\alpha
\left[
\frac{L^2}{2}
-
\gamma_a\delta
+
\gamma_b c_a
\right]a_k
\\
&+
\alpha
\left[
\frac{1}{2}
-
\gamma_b\delta
\right]b_k.
\label{eqa061}
\endaligned
\end{equation}

\noindent
Based on $\gamma_b=\frac{1}{\delta}$, we can directly obtain
\begin{equation}
\frac{1}{2}-\gamma_b\delta
=
-\frac{1}{2}.
\label{eqa062}
\end{equation}

\noindent
Moreover, by using $\gamma_a=\frac{\delta L^2+2c_a}{\delta^2}$ and $\gamma_b=\frac{1}{\delta}$, we can obtain
\begin{equation}
\aligned
\frac{L^2}{2}
-
\gamma_a\delta
+
\gamma_b c_a
&=
\frac{L^2}{2}
-
L^2
-
2\gamma_b c_a
+
\gamma_b c_a
\\
&=
-\frac{L^2}{2}
-
\gamma_b c_a.
\endaligned
\label{eqa063}
\end{equation}

\noindent
In addition, based on the stepsize condition \eqref{eqa057}, we can have $\alpha^2(\gamma_a c_x+\gamma_b c_d)\leq\frac{1}{8}$. It follows that
\begin{equation}
\frac{1}{4\alpha}
-
\alpha(\gamma_a c_x+\gamma_b c_d)
=
\frac{1}{\alpha}
\left[
\frac{1}{4}
-
\alpha^2(\gamma_a c_x+\gamma_b c_d)
\right]
\ge
\frac{1}{8\alpha}.
\label{eqa064}
\end{equation}
By substituting \eqref{eqa062}, \eqref{eqa063}, and \eqref{eqa064} into \eqref{eqa061}, we can finally obtain
\begin{equation}
\Phi_{k+1}
\leq
\Phi_k
-
\frac{1}{8\alpha}s_k
-
\alpha
\left(
\frac{L^2}{2}
+
\gamma_b c_a
\right)a_k
-
\frac{\alpha}{2}b_k.
\label{eqa065}
\end{equation}
By summing \eqref{eqa065} from $k=0$ to $M-1$ and using $\Phi_M\ge0$, we can obtain
\[
\aligned
&
\frac{1}{8\alpha}
\sum_{k=0}^{M-1}s_k
+
\alpha
\left(
\frac{L^2}{2}
+
\gamma_b c_a
\right)
\sum_{k=0}^{M-1}a_k
\\
&\qquad
+
\frac{\alpha}{2}
\sum_{k=0}^{M-1}b_k
\leq
\Phi_0-\Phi_M
\leq
\Phi_0.
\endaligned
\]
By letting $M\to\infty$, we can arrive at
\begin{equation}
\sum_{k=0}^{\infty}s_k<\infty,
\qquad
\sum_{k=0}^{\infty}a_k<\infty,
\qquad
\sum_{k=0}^{\infty}b_k<\infty.
\label{eqa066}
\end{equation}

\noindent
Since $s_k$, $a_k$, and $b_k$ are nonnegative, based on \eqref{eqa066}, we can obtain $s_k\to0$, $a_k\to0$, and $b_k\to0$. Since $a_k\to0$, we can obtain $\lim_{k\to\infty} (W_i(k)-\bar W(k))=0_{n_x \times n_x}$, $\forall i\in\Vset$. Then, for any $i,j\in\Vset$, by using the triangle inequality, we can obtain
\[
\aligned
\|W_i(k)-W_j(k)\|_F
\leq&
\|W_i(k)-\bar W(k)\|_F
\\
&+
\|W_j(k)-\bar W(k)\|_F.
\endaligned
\]
Thus, it follows $\lim_{k\to\infty}(W_i(k)-W_j(k))=0_{n_x \times n_x}$, $\forall i,j\in\Vset$, which finishes the proof of the result 2) of Theorem \ref{thm2}.

We then prove the convergence of the projected-gradient mapping. Define $P_k=\Pi_{\Wset}\left(\bar W(k)- \frac{\alpha}{N} \nabla F(\bar W(k))\right)$. By using \eqref{eqa046} and the result 3) of Lemma \ref{lem3}, we can have
\begin{equation}
\label{eqa067}
\aligned
\|\tilde W_i(k)-P_k\|_F
&\leq
\Big\|
W_i(k)-\bar W(k)
\\
&\qquad
-\alpha
\bigl(
Z_i(k)-\nabla F(\bar W(k))/N
\bigr)
\Big\|_F
\\
&\leq
\|W_i(k)-\bar W(k)\|_F
\\
&\qquad
+
\alpha
\|Z_i(k)-\nabla F(\bar W(k))/N\|_F.
\endaligned
\end{equation}
Moreover, based on $\Delta_i(k)=\tilde W_i(k)-W_i(k)$, we can write
\[
\aligned
\bar W(k)-P_k
={}&
\bar W(k)-W_i(k)
-
\Delta_i(k)
\\
&+
\tilde W_i(k)-P_k.
\endaligned
\]
By using the triangle inequality and \eqref{eqa067}, we can obtain
\[
\aligned
\|\bar W(k)-P_k\|_F
\leq&
2\|W_i(k)-\bar W(k)\|_F
+
\|\Delta_i(k)\|_F
\\
&+
\alpha
\|Z_i(k)-\nabla F(\bar W(k))/N\|_F.
\endaligned
\]
Thus, we can further obtain
\[
\aligned
\|\bar W(k)-P_k\|_F^2
\leq&
12\|W_i(k)-\bar W(k)\|_F^2
+
3\|\Delta_i(k)\|_F^2
\\
&+
3\alpha^2
\|Z_i(k)-\nabla F(\bar W(k))/N\|_F^2.
\endaligned
\]
By summing the above inequality over $i=1,\dots,N$, dividing both sides by $N$, and using \eqref{eqa052}, we can obtain
\begin{equation}
\label{eqa068}
\|\bar W(k)-P_k\|_F^2
\leq
\frac{12+3\alpha^2L^2}{N}a_k+
\frac{3}{N}s_k
+
\frac{3\alpha^2}{N}b_k.
\end{equation}

\noindent Next, we are to establish the relationship between $\|\bar W(k)-P_k\|_F$ and $\|\Gamma(\bar W(k))\|_F$. To this end, we denote
\[
G_k=\nabla F(\bar W(k)), \quad Q_k=\Pi_{\Wset}(\bar W(k)-G_k)
\]

\noindent  and then we can obtain $\Gamma(\bar W(k))=\bar W(k)-Q_k$. 
By applying the result 2) of Lemma \ref{lem3}, with $X=\bar W(k)-\frac{\alpha}{N}G_k$, $Y=P_k$, and $U=Q_k$, we have

\[
\Big\langle
\bar W(k)-\frac{\alpha}{N}G_k-P_k,\;
Q_k-P_k
\Big\rangle_F\leq0
\]

\noindent to which we substitute $Q_k=\bar W(k)-\Gamma(\bar W(k))$ to derive
\begin{equation}
\label{eqa069}
\Big\langle
\bar W(k)-\frac{\alpha}{N}G_k-P_k,\;
\bar W(k)-\Gamma(\bar W(k))-P_k
\Big\rangle_F\leq0.
\end{equation}

\noindent By applying the result 2) of Lemma \ref{lem3} with $X=\bar W(k)-G_k$, $Y=Q_k$, and $U=P_k$, we have
\[
\Big\langle
\bar W(k)-G_k-Q_k,\;
P_k-Q_k
\Big\rangle_F\leq0
\]

\noindent to which we substitute $\bar W(k)-Q_k=\Gamma(\bar W(k))$ to deduce
\begin{equation}
\label{eqa070}\Big\langle
G_k-\Gamma(\bar W(k)),\;
\bar W(k)-\Gamma(\bar W(k))-P_k
\Big\rangle_F\leq0.
\end{equation}

\noindent By multiplying \eqref{eqa070} by $\frac{\alpha}{N}$ and adding it to \eqref{eqa069}, we can obtain
\[
\Big\langle
\bar W(k)-\frac{\alpha}{N}\Gamma(\bar W(k))-P_k,\;
\bar W(k)-\Gamma(\bar W(k))-P_k
\Big\rangle_F\leq0
\]

\noindent which can be reduced to
\[
\aligned
&\|\bar W(k)-P_k\|_F^2+\frac{\alpha}{N}\|\Gamma(\bar W(k))\|_F^2\\
&\quad\leq
\Big(1+\frac{\alpha}{N}\Big)
\bigl\langle\bar W(k)-P_k,\,\Gamma(\bar W(k))\bigr\rangle_F. 
\endaligned
\]

\noindent By using the Cauchy-Schwarz
inequality, we can arrive at
\[
\aligned
&\|\bar W(k)-P_k\|_F^2+\frac{\alpha}{N}\|\Gamma(\bar W(k))\|_F^2\\
&\quad\leq
\Big(1+\frac{\alpha}{N}\Big)
\|\bar W(k)-P_k\|_F\,\|\Gamma(\bar W(k))\|_F
\endaligned
\]

\noindent which implies
\begin{equation}
    \label{eqa071}
    \aligned
&\Bigl(\|\bar W(k)-P_k\|_F-\|\Gamma(\bar W(k))\|_F\Bigr)\\
&\quad\times\Bigl(\|\bar W(k)-P_k\|_F-\frac{\alpha}{N}\|\Gamma(\bar W(k))\|_F\Bigr)\leq0.
\endaligned
\end{equation}

\noindent If $\frac{\alpha}{N} <1$, then we can  
leverage \eqref{eqa071} to derive
\[
\frac{\alpha}{N}\|\Gamma(\bar W(k))\|_F \leq \|\bar W(k)-P_k\|_F \leq \|\Gamma(\bar W(k))\|_F
\]

\noindent which further yields
\begin{equation}
\label{eqa072}
\|\Gamma(\bar W(k))\|_F\leq \frac{N}{\alpha} \|\bar W(k)-P_k\|_F.
\end{equation}

\noindent If $\frac{\alpha}{N} \geq 1$, then we can  
leverage \eqref{eqa071} to derive
\[
\|\Gamma(\bar W(k))\|_F \leq \|\bar W(k)-P_k\|_F \leq \frac{\alpha}{N} \|\Gamma(\bar W(k))\|_F
\]

\noindent which further yields
\begin{equation}
\label{eqa073}
\|\Gamma(\bar W(k))\|_F\leq \|\bar W(k)-P_k\|_F.
\end{equation}

\noindent By summarizing the two cases of \eqref{eqa072} and \eqref{eqa073}, we can have
\begin{equation}
\label{eqa074}
\|\Gamma(\bar W(k))\|_F\leq\theta\|\bar W(k)-P_k\|_F.
\end{equation}

\noindent where $
\theta=\max \{1,\frac{N}{\alpha}\}$. 
By combining \eqref{eqa068} and \eqref{eqa074}, we can obtain
\begin{equation}
\aligned
\|\Gamma(\bar W(k))\|_F^2
\leq&
\frac{\theta^2(12+3\alpha^2L^2)}{N}a_k
+
\frac{3\theta^2}{N}s_k
+
\frac{3\theta^2\alpha^2}{N}b_k.
\endaligned
\label{eqa075}
\end{equation}

\noindent
Since $s_k\to0$, $a_k\to0$, and $b_k\to0$, by using \eqref{eqa075}, we can prove \eqref{eqa059} and thus obtain the result 3) of Theorem \ref{thm2}.

Finally, we are to prove the stationarity of every cluster point. Because $\bar W(k)\in\Wset$ holds and $\Wset$ is compact, the sequence $\{\bar W(k)\}$ has at least one cluster point. Let $\bar W(k_\ell)\to W^\star$. Based on \eqref{eqa059}, we have $\Gamma(\bar W(k_\ell))\to 0_{n_x \times n_x}$. Since $\nabla F$ and $\Pi_{\Wset}$ are continuous by Lemmas \ref{lem2} and \ref{lem3}, $\Gamma$ is continuous. By letting $\ell\to\infty$, we can obtain $\Gamma(W^\star)=0_{n_x \times n_x}$. According to Lemma \ref{lem8}, every cluster point $W^\star$ of $\{\bar W(k)\}$ is a stationary point of the constrained optimization problem \eqref{eqa004}, which proves the result 4). This completes the whole proof of Theorem \ref{thm2}.
\end{proof}

\begin{rem}
    \label{rem6}
By Theorem \ref{thm2}, we have proved that Algorithm \ref{alg:proposed} can fully address the distributed parameter learning problem introduced in Section \ref{sec2}. To be specific, the result 1) shows that the local parameter copies of all nodes stay in the constraint set $\Wset$.  
Further, the result 2) shows all nodes asymptotically reach a consensus on the parameter matrix. In addition, the results 3) and 4) state that the average parameter $\bar W(k)$ asymptotically satisfies the stationary condition \eqref{eqa005} and in particular, every cluster point of $\{\bar W(k)\}$ is a stationary point of the constrained optimization problem \eqref{eqa004}. 
It is worth noticing that, although Algorithm \ref{alg:proposed} is distributed, the obtained convergence result is of the same type as that of the centralized projected gradient method applied to \eqref{eqa004}. 
In other words, the local parameter copies asymptotically reach consensus and approach the set of stationary points of \eqref{eqa004}, and no central node is required throughout the learning process.
\end{rem}

\begin{rem}
    \label{rem7}
On the other hand, Theorem \ref{thm2} does not guarantee the convergence of the sequence $\{\bar W(k)\}$ itself, nor does it ensure that its cluster points are minimizers of the problem \eqref{eqa004}. To be specific, the result 3) only shows that $\{\bar W(k)\}$ asymptotically approaches the set of stationary points of \eqref{eqa004}. Since this set may have infinitely many stationary points that are not isolated from each other, different subsequences of $\{\bar W(k)\}$ may approach different stationary points. 
Hence, $\{\bar W(k)\}$ may have more than one cluster point and fail to converge. Moreover, the optimization problem \eqref{eqa004} is nonconvex in general. For a nonconvex optimization problem, the stationary condition \eqref{eqa005} is only a necessary condition for optimality (see, e.g., \cite{b:16,n:04}). Therefore, Theorem \ref{thm2} does not guarantee that the cluster points of $\{\bar W(k)\}$ are local minimizers of \eqref{eqa004}. In fact, the result of Theorem \ref{thm2} belongs to a standard class of convergence results of consensus optimization for nonconvex functions (see, e.g., 
\cite{dls:16,ss:19}).
\end{rem}

\section{Extension to GNNs with Step-Dependent Parameter Matrices}
\label{sec6}
In Sections \ref{sec2}--\ref{sec5}, the parameter matrix $W$ is shared by all the propagation steps and the dimension of the representation is the same at all the propagation steps. In this section, we extend the proposed methods and results to the GNNs, where different parameter matrices are used at different propagation steps and the dimension of the representation can be different from step to step, as in the standard GCN \cite{kw:17}. 

Consider the same graph $\G$ and the same normalized adjacency matrix $\hat A$ as in Section \ref{sec2}. Each node $i\in\Vset$ is associated with a representation $x_i(t)\in\R^{n_t}$ at the propagation step $t$, where the dimension $n_t$ can be different at different steps, and the initial representation $x_i(0)\in\R^{n_0}$ of each node is given. For $t=0,1,\dots,T-1$, the aggregated representation $h_i(t)\in\R^{n_t}$ of the node $i$ is given by \eqref{eqa001}, and the forward propagation \eqref{eqa002} is replaced by
\begin{equation}
x_i(t+1)=\phi\bigl(W(t)h_i(t)\bigr)
\label{eqa076}
\end{equation}

\noindent where $W(t)\in\R^{n_{t+1}\times n_t}$ is the parameter matrix at the propagation step $t$. The output of the node $i$ is given by $y_i(t)=C_i(t)x_i(t)$, where $C_i(t)\in\R^{p_i\times n_t}$ is given. We collect the parameter matrices as $W_{0:T-1}=(W(0),\dots,W(T-1))$, which belongs to the space $\R^{n_1\times n_0}\times\cdots\times\R^{n_T\times n_{T-1}}$, and define the loss function:
\begin{equation}
F(W_{0:T-1})=\sum_{t=1}^{T}\sum_{i=1}^{N}\|C_i(t)x_i(t)-y_i^{\mathrm{target}}(t)\|_2^2
\label{eqa077}
\end{equation}

\noindent where $x_i(t)$, $t=1,\dots,T$, are generated by \eqref{eqa001} and \eqref{eqa076} from the given initial representations $x_i(0)$, $i\in\Vset$. For every $t=0,1,\dots,T-1$, a nonempty compact convex constraint set $\Wset_t\subset\R^{n_{t+1}\times n_t}$ is introduced for $W(t)$, and we denote $\Wset_{0:T-1}=\Wset_0\times\cdots\times\Wset_{T-1}\subset \R^{n_1\times n_0}\times\cdots\times\R^{n_T\times n_{T-1}}$. Then, the centralized learning problem is formulated as
\begin{equation}
\min_{W_{0:T-1}\in\Wset_{0:T-1}}F(W_{0:T-1}).
\label{eqa078}
\end{equation}

\noindent Then, the gradient of $F$ can be given by
\[
\aligned
\nabla F(W_{0:T-1})=(\nabla_{W(0)}F(W_{0:T-1}),\dots,\\
\nabla_{W(T-1)}F(W_{0:T-1})).
\endaligned
\] 

\noindent In addition, $W_{0:T-1}^\star=(W^\star(0),\dots,W^\star(T-1))\in\Wset_{0:T-1}$ is called a stationary point of \eqref{eqa078} if
\begin{equation}
0_{n_{t+1}\times n_t}\in\nabla_{W(t)}F(W_{0:T-1}^\star)+N_{\Wset_t}(W^\star(t))
\label{eqa079}
\end{equation}

\noindent holds for $t=0,1,\dots,T-1$.

To solve \eqref{eqa078} in a distributed manner, let $W_i(t)\in\R^{n_{t+1}\times n_t}$ denote the local copy of $W(t)$ of the node $i$, and then the forward propagation \eqref{eqa076} is replaced by $x_i(t+1)=\phi(W_i(t)h_i(t))$. Denote $\bm W(t)=\col(W_1(t),\dots,W_N(t))\in\R^{Nn_{t+1}\times n_t}$ and $\bm W_{0:T-1}=(\bm W(0),\dots,\bm W(T-1))$. Then, the loss function is described by
\begin{equation}
J(\bm W_{0:T-1})=\sum_{t=1}^{T}\sum_{i=1}^{N}\|C_i(t)x_i(t)-y_i^{\mathrm{target}}(t)\|_2^2
\label{eqa080}
\end{equation}

\noindent where $x_i(t)$, $t=1,\dots,T$, are now generated by \eqref{eqa001} and $x_i(t+1)=\phi(W_i(t)h_i(t))$ from the given initial representations $x_i(0)$, $i\in\Vset$. As in \eqref{eqa008}, $F(W_{0:T-1})=J(\bm W_{0:T-1})$ holds when $W_1(t)=\cdots=W_N(t)=W(t)$ for all $t=0,1,\dots,T-1$. Therefore, the distributed learning problem is formulated as
\begin{equation}
\aligned
\min_{\{W_i(t)\}}\quad
&J(\bm W_{0:T-1})\\
\mathrm{s.t.}\quad
W_i(t)&=W_j(t),&\qquad &\forall (i,j)\in\Eset,\ t=0,\dots,T-1\\
W_i(t)&\in\Wset_t,&\qquad &\forall i\in\Vset,\ t=0,\dots,T-1
\endaligned
\label{eqa081}
\end{equation}

\noindent which is equivalent to \eqref{eqa078} since the graph $\G$ is connected. At the learning iteration $k$, let $W_i(k,t)$ and $\bm W(k,t)$ denote the local copy of the node $i$ and the stacked parameter of the propagation step $t$, respectively, and denote $\bm W_{0:T-1}(k)=(\bm W(k,0),\dots,\bm W(k,T-1))$. Then, the forward propagation \eqref{eqa010} is replaced by
\begin{equation}
\aligned
h_i^k(t)&=\sum_{j\in\mathcal{N}_i\cup\{i\}}\hat a_{ij}x_j^k(t)\\
x_i^k(t+1)&=\phi\bigl(W_i(k,t)h_i^k(t)\bigr)
\endaligned
\label{eqa082}
\end{equation}

\noindent with $x_i^k(0)=x_i(0)$, and the output error is defined as $e_i^k(t)=C_i(t)x_i^k(t)-y_i^{\mathrm{target}}(t)$, $t=1,\dots,T$. Accordingly, the objective is to design a distributed updating algorithm of $W_i(k,t)$ for every $t=0,1,\dots,T-1$ such that 
\begin{enumerate}
    \item $W_i(k,t)\in\Wset_t$ holds for all $i\in\Vset$, $t=0,1,\dots,T-1$, and $k\ge0$; 
    \item $\lim_{k\to\infty}(W_i(k,t)-W_j(k,t))=0_{n_{t+1}\times n_t}$ holds for all $i,j\in\Vset$ and $t=0,1,\dots,T-1$; 
    \item every cluster point of the average parameter $\bar W_{0:T-1}(k)$ is a stationary point of \eqref{eqa078}, where $\bar W_{0:T-1}(k)=(\frac{1}{N}\sum_{i=1}^{N}W_i(k,0),\dots,\frac{1}{N}\sum_{i=1}^{N}W_i(k,T-1))$.
\end{enumerate}

As discussed in Section \ref{sec3}, to address the above-mentioned distributed learning problem, the first step is to obtain the block gradient $\nabla_{W_i(t)}J\bigl(\bm W_{0:T-1}(k)\bigr)$ in a distributed way, which yields the distributed backpropagation for this class of GNNs. To this end, we denote $z_i^k(t)=W_i(k,t)h_i^k(t)\in\R^{n_{t+1}}$ and $S_i^k(t)=D_\phi(z_i^k(t))\in\R^{n_{t+1}\times n_{t+1}}$. Then, the block gradient of $J$ with respect to $W_i(t)$ can be obtained in the following theorem.

\begin{thm}
\label{thm3}
Let $\lambda_i^k(t)\in\R^{n_t}$, $t=1,\dots,T$, be given by
\begin{equation}
\lambda_i^k(T)=2C_i^\top(T)e_i^k(T)
\label{eqa083}
\end{equation}
and
\begin{equation}
\lambda_i^k(t)
=
2C_i^\top(t)e_i^k(t)
+
\sum_{j\in\mathcal N_i\cup\{i\}}
\hat a_{ij}
W_j^\top(k,t)
S_j^k(t)
\lambda_j^k(t+1)
\label{eqa084}
\end{equation}
for $t=T-1,\dots,1$. Then, for $t=0,1,\dots,T-1$, the block gradient of $J(\bm W_{0:T-1}(k))$ with respect to $W_i(t)$ is given by
\begin{equation}
\nabla_{W_i(t)}J\bigl(\bm W_{0:T-1}(k)\bigr)
=
S_i^k(t)\lambda_i^k(t+1)\bigl(h_i^k(t)\bigr)^\top.
\label{eqa085}
\end{equation}
\end{thm}

\begin{proof}
The proof can be obtained by following the steps of the proof of Theorem \ref{thm1}, which is thus omitted here.
\end{proof}

\begin{rem}
\label{rem8}
The distributed backpropagation \eqref{eqa083}, \eqref{eqa084}, and \eqref{eqa085} can be implemented in the same distributed manner as that in Remark \ref{rem3}.
In addition, if only the output at the last propagation step is supervised in the loss function as in the standard GNNs, i.e., 
\eqref{eqa080} only contains the terms with $t=T$, then  \eqref{eqa084} can reduce to
\begin{equation}
\lambda_i^k(t)
=
\sum_{j\in\mathcal N_i\cup\{i\}}
\hat a_{ij}
W_j^\top(k,t)
S_j^k(t)
\lambda_j^k(t+1)
\label{eqa086}
\end{equation}

\noindent for $t=T-1,\dots,1$, while \eqref{eqa083} and \eqref{eqa085} remain unchanged. In this case, \eqref{eqa083}, \eqref{eqa086}, and \eqref{eqa085} can give the distributed backpropagation of the standard GNN in, e.g., \cite{kw:17}, where the parameter matrices and the dimensions of the representations are step-dependent and only the output at the last propagation step is supervised in the loss function. 
\end{rem}

After obtaining the block gradients, we stack them as $\bm g(\bm W_{0:T-1})=(\bm g_0(\bm W_{0:T-1}),\dots,\bm g_{T-1}(\bm W_{0:T-1}))$ where 
\[
\aligned
\bm g_t(\bm W_{0:T-1})=\col(\nabla_{W_1(t)}J(\bm W_{0:T-1}),\dots,\\
\nabla_{W_N(t)}J(\bm W_{0:T-1})).
\endaligned
\]

\noindent Let $\Omega_t=\{\col(W_1,\dots,W_N):W_i\in\Wset_t,\ i\in\Vset\}$, $t=0,1,\dots,T-1$, $\Omega_{0:T-1}=\Omega_0\times\cdots\times\Omega_{T-1}$, and $\|\bm U_{0:T-1}\|_F=(\sum_{t=0}^{T-1}\|\bm U(t)\|_F^2)^{1/2}$ for any $\bm U_{0:T-1}=(\bm U(0),\dots,\bm U(T-1))$. Then, by following similar steps to those in the proof of Lemma \ref{lem2}, we can derive that there exists a constant $\hat{L}>0$ such that
\begin{equation}
\|\bm g(\bm U_{0:T-1})-\bm g(\bm V_{0:T-1})\|_F\leq \hat{L}\|\bm U_{0:T-1}-\bm V_{0:T-1}\|_F
\label{eqa087}
\end{equation}

\noindent holds for any $\bm U_{0:T-1},\bm V_{0:T-1}\in\Omega_{0:T-1}$. 

By using the similar gradient-tracking technique in Section \ref{sec4}, we let each node $i$ be associated with the auxiliary variables $Z_i(k,t)\in\R^{n_{t+1}\times n_t}$, $t=0,1,\dots,T-1$, which are to track the gradient averages $\frac{1}{N}\sum_{j=1}^{N}g_j(k,t)$, where $g_j(k,t)=\nabla_{W_j(t)}J(\bm W_{0:T-1}(k))$ denotes the block gradient of the node $j$ at the learning iteration $k$ given by \eqref{eqa085}. Then, the distributed learning algorithm can be given by 
\begin{align}
\tilde W_i(k,t)&=\Pi_{\Wset_t}\bigl(W_i(k,t)-\alpha Z_i(k,t)\bigr)
\label{eqa088}\\
W_i(k+1,t)&=\sum_{j\in\mathcal N_i\cup\{i\}}b_{ij}\tilde W_j(k,t)
\label{eqa089}\\
Z_i(k+1,t)&=\sum_{j\in\mathcal N_i\cup\{i\}}b_{ij}Z_j(k,t)+g_i(k+1,t)-g_i(k,t)
\label{eqa090}
\end{align}

\noindent for $t=0,1,\dots,T-1$ and the initial conditions are given by $W_i(0,t)\in\Wset_t$ and $Z_i(0,t)=g_i(0,t)$, which  is summarized in Algorithm \ref{alg:sd}. In addition, the convergence of the distributed learning is provided in the following theorem.

\begin{algorithm}[t]
\caption{Consensus-Based Distributed Learning with Step-Dependent Parameters (for the node $i$)}
\label{alg:sd}
\begin{algorithmic}[1]
\REQUIRE $\{\hat a_{ij}\}_{j\in\mathcal N_i\cup\{i\}}$, $\{b_{ij}\}_{j\in\mathcal N_i\cup\{i\}}$, $\{y_i^{\mathrm{target}}(t)\}_{t=1}^{T}$, $\{C_i(t)\}_{t=1}^{T}$, $x_i(0)$, $\{W_i(0,t)\in\Wset_t\}_{t=0}^{T-1}$, $\alpha$, $\beta$, and $T$
\FOR{$k=0,1,2,\dots$}
\STATE Reset $x_i^{k}(0)=x_i(0)$
\FOR{$t=0,1,\dots,T-1$}
\STATE Exchange $x_i^{k}(t)$ with neighbors and then calculate $h_i^{k}(t)$ according to \eqref{eqa082}
\STATE Calculate $z_i^{k}(t)=W_i(k,t)h_i^{k}(t)$, $S_i^k(t)=D_\phi(z_i^{k}(t))$, and $x_i^{k}(t+1)=\phi(z_i^{k}(t))$
\ENDFOR
\STATE Calculate $e_i^{k}(t)=C_i(t) x_i^{k}(t)-y_i^{\mathrm{target}}(t)$, $t=1,\dots,T$
\STATE Calculate $\lambda_i^{k}(T)$ according to \eqref{eqa083}
\FOR{$t=T-1,T-2,\dots,1$}
\STATE Exchange $W_i^\top(k,t)S_i^{k}(t)\lambda_i^{k}(t+1)$ with neighbors and calculate $\lambda_i^{k}(t)$ according to \eqref{eqa084}
\ENDFOR
\STATE Calculate $g_i(k,t)$, $t=0,\dots,T-1$, according to \eqref{eqa085}
\IF{$k=0$}
\STATE Set $Z_i(0,t)=g_i(0,t)$, $t=0,\dots,T-1$
\ELSE
\STATE Exchange $Z_i(k-1,t)$, $t=0,\dots,T-1$, with neighbors and use the stored $g_i(k-1,t)$ to calculate $Z_i(k,t)$ according to \eqref{eqa090}
\ENDIF
\STATE Calculate $\tilde W_i(k,t)$, $t=0,\dots,T-1$, according to \eqref{eqa088}
\STATE Exchange $\tilde W_i(k,t)$, $t=0,\dots,T-1$, with neighbors and calculate $W_i(k+1,t)$ according to \eqref{eqa089}
\ENDFOR
\end{algorithmic}
\end{algorithm}

\begin{thm}
\label{thm4}
If Algorithm \ref{alg:sd} is applied with a constant stepsize $\alpha$ satisfying \eqref{eqa057} with $L$ replaced by $\hat{L}$ (also in $c_a$, $c_d$, and $\gamma_a$), then the following four results hold:
\begin{enumerate}
\item [1)] $W_i(k,t)\in\Wset_t$ holds for every $i\in\Vset$, $t=0,1,\dots,T-1$, and $k\ge0$;
\item [2)] $\lim_{k\to\infty}(W_i(k,t)-W_j(k,t))=0_{n_{t+1}\times n_t}$ holds for all $i,j\in\Vset$ and $t=0,1,\dots,T-1$;
\item [3)] $\lim_{k\to\infty}\Gamma_t(\bar W_{0:T-1}(k))=0_{n_{t+1}\times n_t}$ holds for all $t=0,1,\dots,T-1$, where $\Gamma_t(W_{0:T-1})=W(t)-\Pi_{\Wset_t}\bigl(W(t)-\nabla_{W(t)}F(W_{0:T-1})\bigr)$;
\item [4)] every cluster point of $\{\bar W_{0:T-1}(k)\}$ is a stationary point of the constrained optimization problem \eqref{eqa078}.
\end{enumerate}
\end{thm}

\begin{proof}
This proof can be completed by following the same lines of the proof of Theorem \ref{thm2}, which is omitted.
\end{proof}

\begin{rem}
\label{rem9}
Theorem \ref{thm4} shows that the GNNs with the step-dependent parameter matrices and dimensions, which include the standard GNNs in, e.g., \cite{ssdl:21,ozcvss:24}, can also be learned by Algorithm \ref{alg:sd} in a distributed manner. In addition, it is worth noticing that the results of Theorem \ref{thm4} are obtained under the constant stepsize $\alpha$. In the distributed learning of GNNs in \cite{ssdl:21}, if a constant stepsize is adopted, then the consensus error of the parameters and the stationarity measure can only converge to a neighborhood of zero. The convergence to zero requires a diminishing stepsize, which may slow down the convergence speed. 
In \cite{ozcvss:24}, a varying stepsize is adopted but no convergence guarantee is provided. 
In contrast, Theorem \ref{thm4} guarantees the parameter consensus and the stationarity of the cluster points under the constant stepsize such that the slow convergence speed caused by the diminishing stepsize is avoided. This benefits from the gradient-tracking technique, which is not leveraged in \cite{ssdl:21,ozcvss:24}.
\end{rem}

\section{Simulation Results}
\label{sec7}
To illustrate the effectiveness of the consensus-based distributed learning method, we consider the node classification task of the Cora citation network (see, e.g., \cite{kw:17}). To be specific, the nodes and edges represent the papers and citations, respectively. 
In particular, we consider a connected subgraph of the Cora network, which is obtained by repeatedly removing the nodes of degree one\footnote{The degree of the node $i$ is the number of its neighbors, i.e., $d_i=|\mathcal N_i|$.} and then taking the largest connected component. Thus, the graph consists of $N=2051$ nodes and $4635$ undirected edges. The adjacency matrix $A$ is given by $a_{ij}=a_{ji}=1$ if there is a citation between the papers $i$ and $j$, and $a_{ij}=0$ otherwise. The normalized adjacency matrix $\hat A$ can be obtained accordingly.
The node set $\Vset=\{1,\dots,2051\}$ is divided into the training, validation, and test sets with the ratio $8:1:1$, which contain $1637$, $204$, and $210$ nodes, respectively.  
In particular, let $\Vset_{\rm tr}\subset\Vset$ denote the training set. 
In addition, each node $i\in\Vset$ is associated with a feature vector $x_i(0)\in\R^{1433}$ provided by the Cora dataset. 
For the GNN with the step-dependent parameter matrices, we consider $T=2$, $n_0=1433$, $n_1=16$, $n_2=7$, and $\beta=10$, where $n_2$ corresponds to the number of the node classes. For the node output matrices, we consider $C_i(1)=0_{7 \times 16}, \forall i \in \Vset$ and 
\[
C_i(2)=
\left\{
\aligned
&\frac{I_7}{\sqrt{|\Vset_{\rm tr}|}} , & i &\in \Vset_{\rm tr} \\
&0_{7\times 7},& i &\in \Vset \setminus \Vset_{\rm tr}.
\endaligned
\right.
\]

\noindent In other words, only the outputs of the nodes in the training set are supervised at the last propagation step. 
Accordingly, the targets are given by $y_i^{\mathrm{target}}(1)=0_{7 \times 1}, \forall i \in \Vset$ and 
\[
y_i^{\mathrm{target}}(2)=
\left\{
\aligned
&  \frac{\xi_i}{\sqrt{|\Vset_{\rm tr}|}} , & i &\in \Vset_{\rm tr} \\
&0_{7\times 1},& i &\in \Vset \setminus \Vset_{\rm tr}
\endaligned
\right.
\]

\noindent where $\xi_i\in\R^{7}$ is the label vector of the node $i$.\footnote{The seven classes of the nodes are numbered by $1,2,\dots,7$, and the class of each node is given in the Cora dataset. If the node $i$ belongs to the $m$-th class, then the $m$-th element of $\xi_i$ is $1$ and all the other elements of $\xi_i$ are $0$.}
Then, the loss function \eqref{eqa080} becomes
\[
J(\bm W_{0:1})=\frac{1}{|\Vset_{\rm tr}|}\sum_{i\in\Vset_{\rm tr}}\|x_i(2)-\xi_{i}\|_2^2.
\]

\noindent The constraint sets are chosen as $\Wset_t=\{W(t)\in\R^{n_{t+1}\times n_t}:\|W(t)\|_F\leq 10\}$, $t=0,1$, whose projections are given by $\Pi_{\Wset_t}(W)=\min\{1,10/\|W\|_F\}W$. 

To implement Algorithm \ref{alg:sd}, we let $B$ be the Metropolis weight matrix compatible with the graph (see, e.g., \cite{xb:04}), i.e., 
$b_{ij}=1/(1+\max\{d_i,d_j\}), j\in\mathcal N_i$, $b_{ij}=1-\sum_{l\in\mathcal N_i}b_{il}, j=i$, and $b_{ij}=0$, otherwise. Clearly, $B$ is symmetric and doubly stochastic with $b_{ii}>0$, $\forall i\in\Vset$, and thus satisfies \eqref{eqa041}. 
The local parameter copies $W_i(0,t)\in\Wset_t$, $i\in\Vset$, $t=0,1$, are randomly initialized independently of each other. The stepsize is set as $\alpha=15$ and Algorithm \ref{alg:sd} is run for $5\times10^4$ iterations. 

\begin{table}[!t]
\caption{Classification accuracy of GNNs after $5\times10^4$ iterations}
\label{tab:sim}
\centering
\begin{tabular}{lcc}
\hline
 & Distributed learning  & Centralized learning\\
Training set & $96.9\%$ & $96.8\%$  \\
Validation set & $87.8\%$ & $87.8\%$ \\
Test set & $88.1\%$ & $88.1\%$ \\
\hline
\end{tabular}
\end{table}

\begin{figure}[!t]
\centering
\includegraphics[width=0.8\hsize]{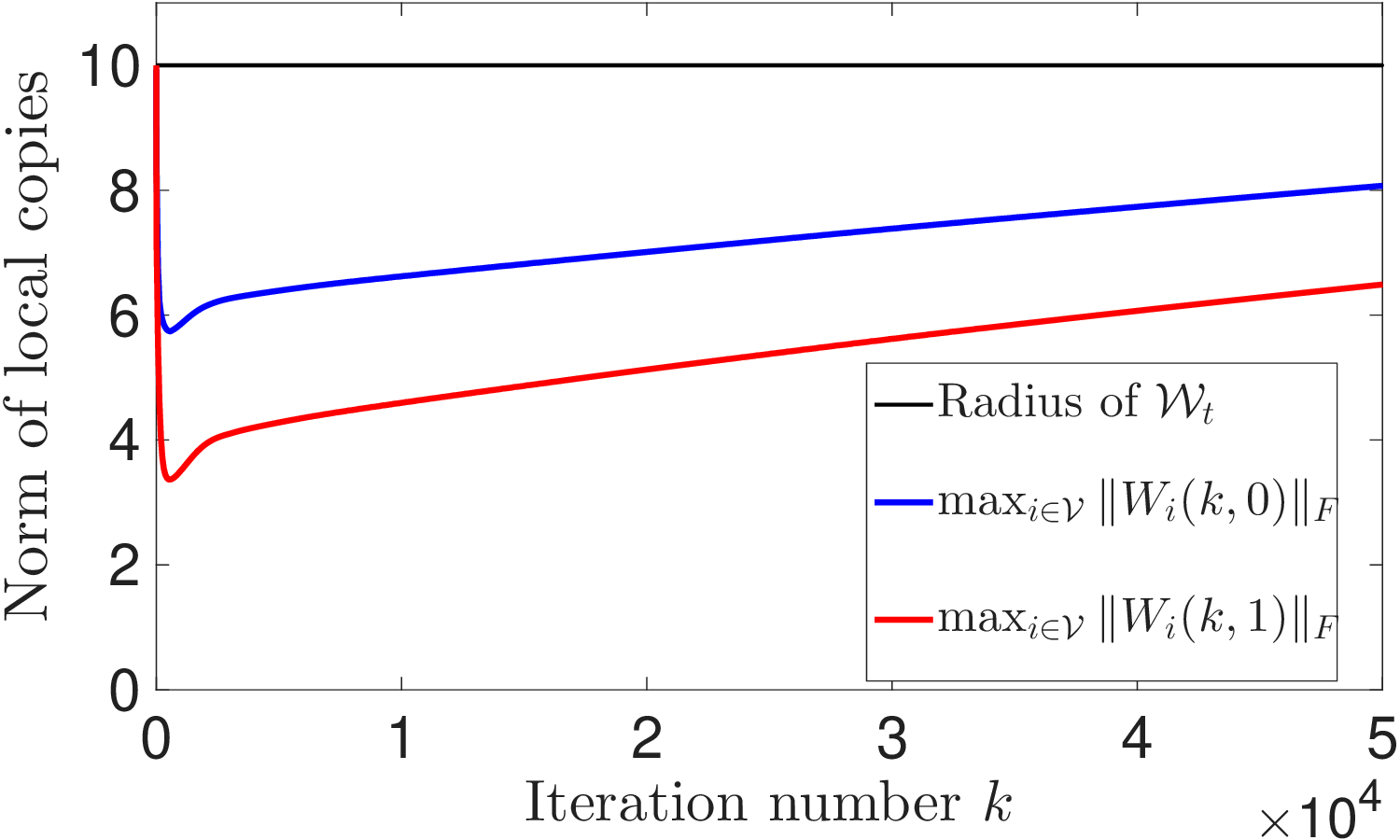}
\caption{The maximum Frobenius norms of the local parameter copies.}
\label{fig3}
\end{figure}

\begin{figure}[!t]
\centering
\includegraphics[width=0.8\hsize]{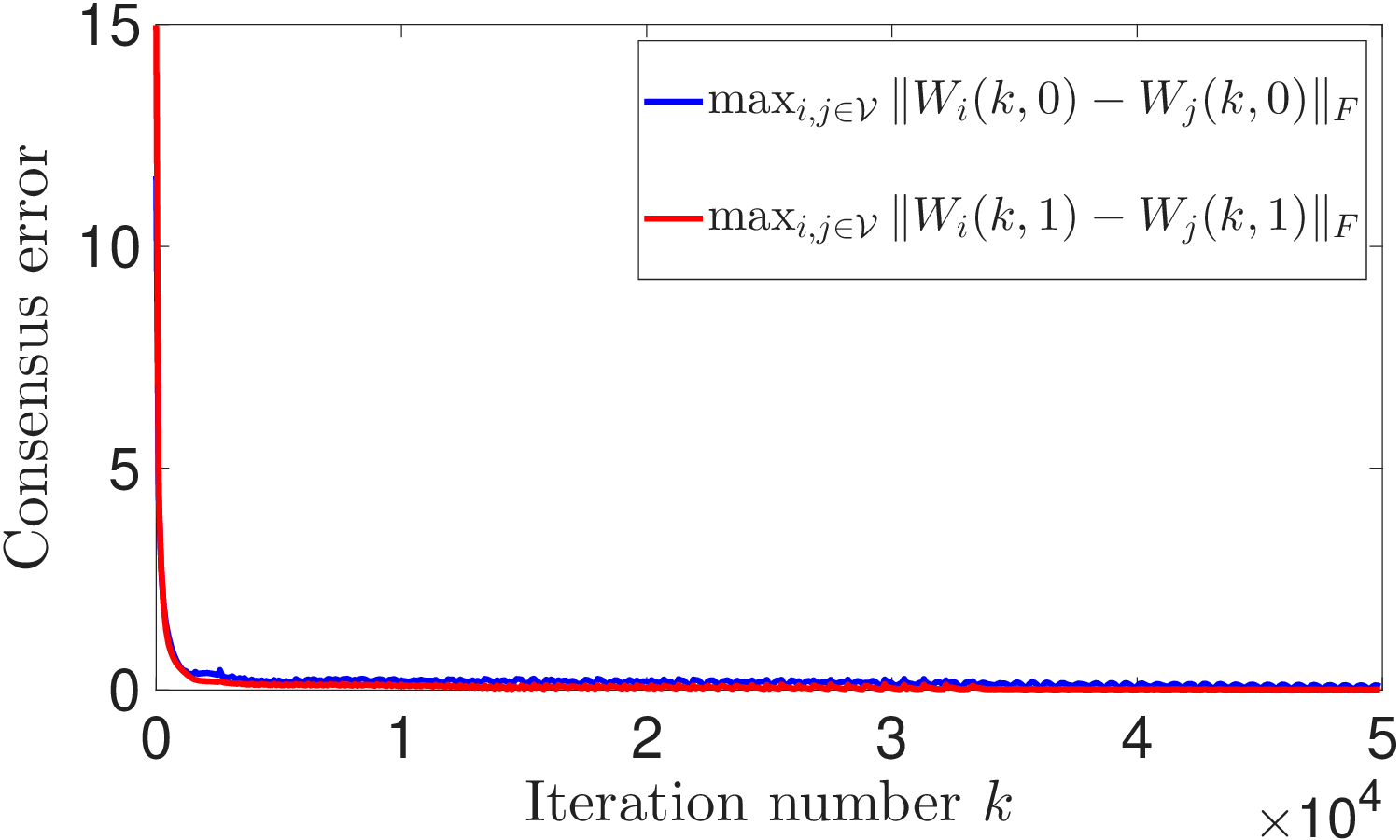}
\caption{The consensus error of the local parameter copies.}
\label{fig4}
\end{figure}

\begin{figure}[!t]
\centering
\includegraphics[width=0.8\hsize]{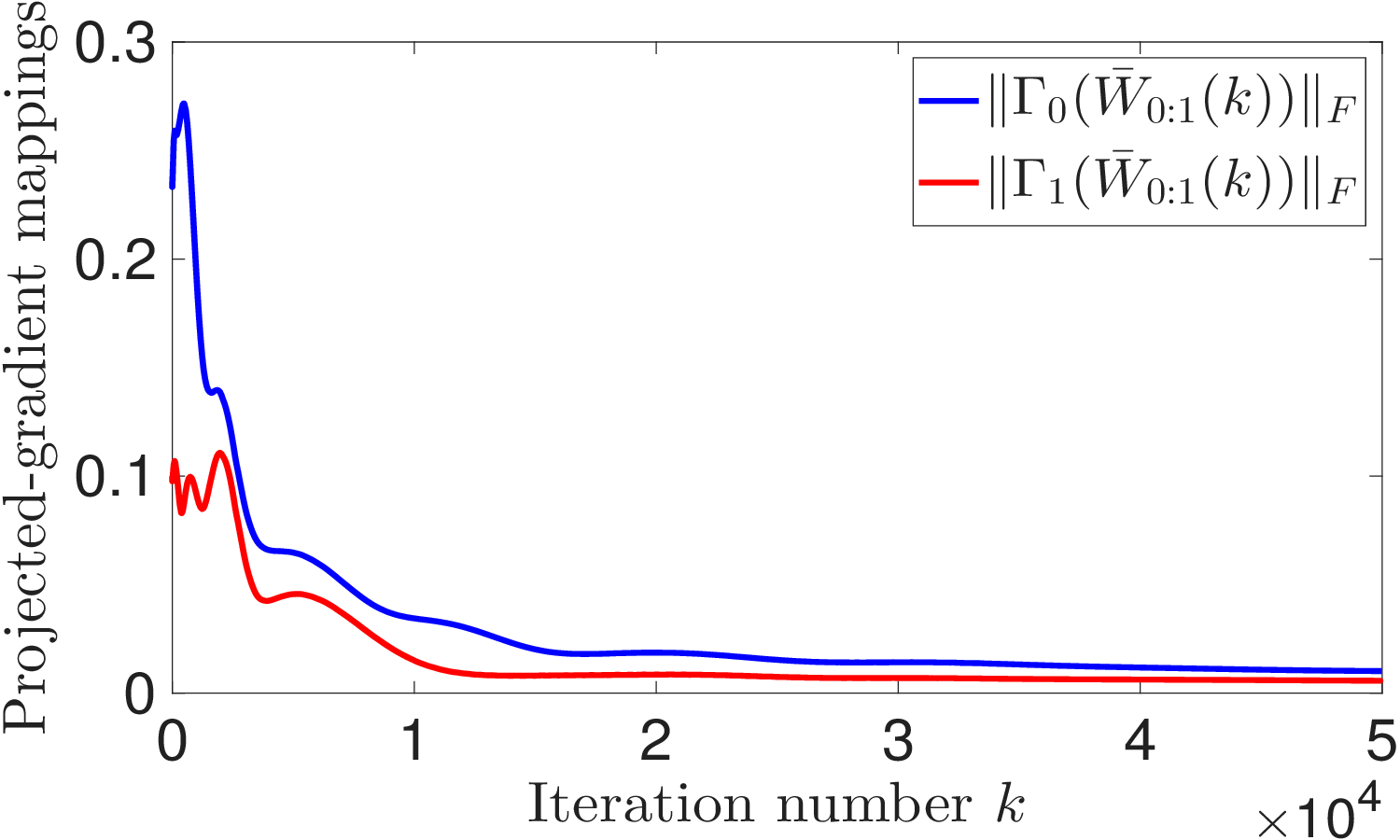}
\caption{The stationarity measures of the average parameter.}
\label{fig5}
\end{figure}

\begin{figure}[!t]
\centering
\includegraphics[width=0.8\hsize]{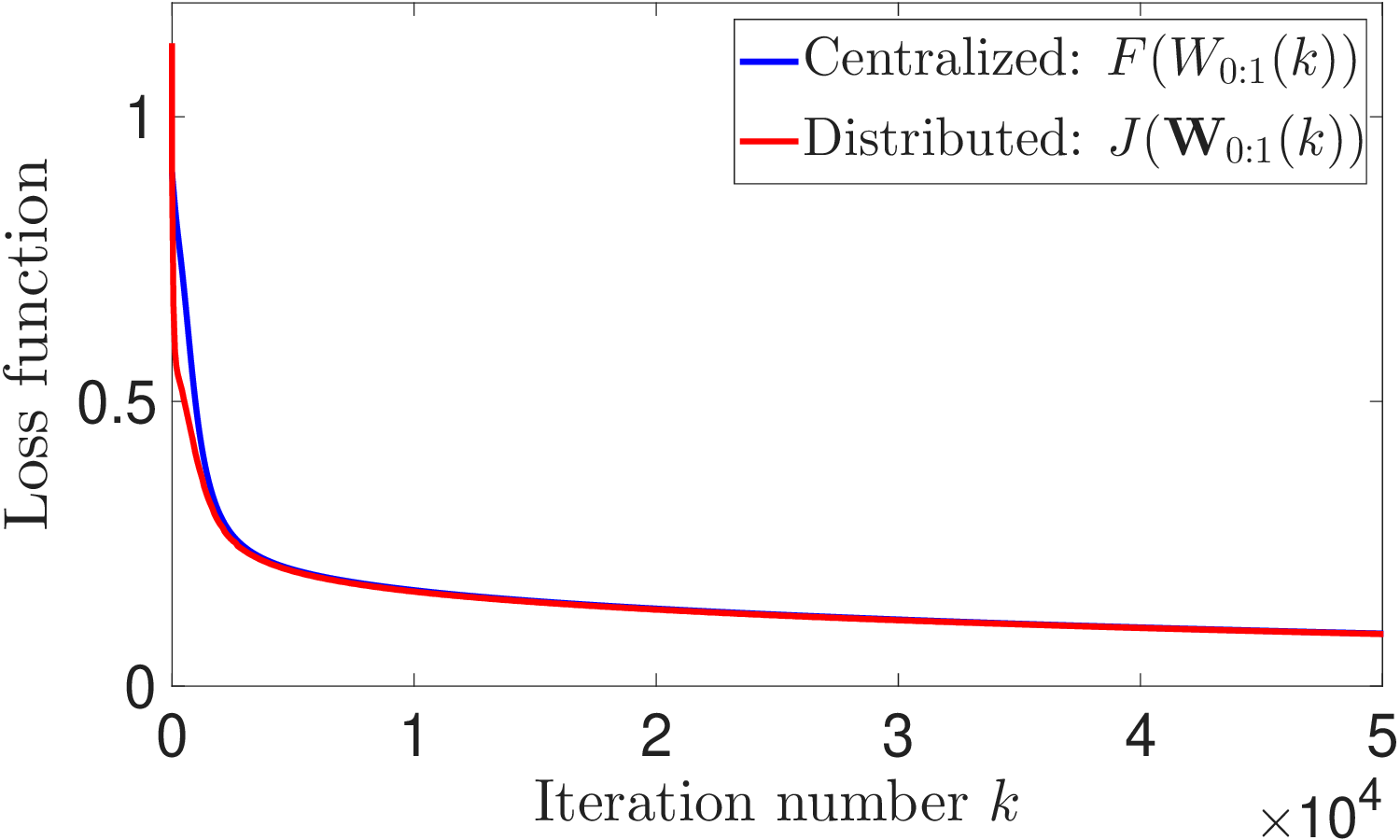}
\caption{The loss functions of the centralized method and Algorithm \ref{alg:sd}.}
\label{fig6}
\end{figure}

The simulation results are presented in Figs. \ref{fig3}--\ref{fig5}.
As illustrated in Fig. \ref{fig3}, 
all the local parameter copies stay in $\Wset_t$ throughout the learning process, which is consistent with the result 1) of Theorem \ref{thm4}. 
To demonstrate the consensus convergence of all the local parameter copies, the consensus errors defined by $\max_{i,j \in \Vset}\|W_i(k,0)-W_j(k,0)\|_F$ and $\max_{i,j \in \Vset}\|W_i(k,1)-W_j(k,1)\|_F$ are plotted in Fig. \ref{fig4}. We can observe that the consensus errors decrease from the order of $10^{1}$ to the order of $10^{-2}$ as the iteration increases, which corresponds to the result 2) of Theorem \ref{thm4}.
To evaluate the convergence of the average parameter $\bar W_{0:1}(k)$ to the set of stationary points, we use the projected-gradient mappings $\|\Gamma_{0}(\bar W_{0:1}(k))\|_F$ and $\|\Gamma_{1}(\bar W_{0:1}(k))\|_F$ to measure the stationarity, and their evolutions are plotted in Fig. \ref{fig5}. These results show that the projected-gradient mappings decrease from the order of $10^{-1}$ to the order of $10^{-2}$, which verifies the result 3) of Theorem \ref{thm4}.

We then compare Algorithm \ref{alg:sd} with the centralized projected gradient method, which is given by
\[
W(k+1,t)=\Pi_{\Wset_t}\left(W(k,t)-\frac{\alpha}{N}\nabla_{W(t)}F(W_{0:1}(k))\right)
\]

\noindent with the initial condition $W(0,t)=\frac{1}{N}\sum_{i=1}^{N}W_i(0,t)$, i.e., the average of the initial values of the local parameter copies. The comparison results are given in Fig. \ref{fig6} and Table \ref{tab:sim}. As illustrated in Fig. \ref{fig6}, the loss functions of these two methods converge to almost the same value as the iteration increases. 
In addition, as shown in Table \ref{tab:sim}, the classification accuracies of the GNN learned by the distributed method are almost the same as those of the centralized method on the training, validation, and test sets. It is worth noting that all results of Algorithm \ref{alg:sd} are obtained with every node only using its own data and the information received from its neighbors, which verifies the effectiveness of the proposed consensus-based distributed learning method of GNNs in Theorem \ref{thm4}.

\section{Conclusions}
\label{sec8}
In this paper, we have solved the  distributed learning issue of GNNs, where the parameters are learned by the nodes 
through the local computation and the information exchange 
among their neighbors, without any central node. 
By employing a tensor-based representation of the derivatives and the chain rule for the matrix variables, we have derived an explicit distributed backpropagation method that enables each node to obtain its exact block gradient of the non-separable loss function based on its own information and the information received from its neighbors.
We have designed a consensus-based distributed learning algorithm by combining the projected gradient method, the gradient-tracking technique, and the weighted averaging among neighbors.
We have rigorously proved that, under a constant stepsize, the local parameter copies of all the nodes stay in the constraint set and achieve the consensus. In addition, every cluster point of their average is a stationary point of the centralized learning problem. 
Furthermore, we have extended the proposed distributed backpropagation, learning algorithm, and convergence results to the GNNs with step-dependent parameter matrices and step-dependent dimensions of the representations.
Finally, we have demonstrated the effectiveness of the proposed consensus-based distributed learning method through the node classification on the Cora citation network.

\appendices

\section{Proof of Lemma \ref{lem1}}\label{apx1}
\begin{proof}
Denote $g_1(X)=\col(g_{11}(X),\dots,g_{1q}(X))\in\R^{p}$ with $p=p_1+\cdots+p_q$, and $h(X)=g_2(g_1(X))$. 
Hence, by using the chain rule \cite[Theorem 18.2]{mn:19}, for $a=1,\dots,m$ and $b=1,\dots,n$, we have
\begin{equation}
\frac{\partial h(X)}{\partial [X]_{a,b}}
=\sum_{l=1}^{q}\sum_{r=1}^{p_l}
\left.\frac{\partial g_2(y)}{\partial [y_l]_r}\right|_{y=g_1(X)}
\frac{\partial [g_{1l}(X)]_r}{\partial [X]_{a,b}}.
\label{eqa091}
\end{equation}

\noindent It is immediate to obtain
\begin{equation}
\frac{\partial g_2(y)}{\partial [y_l]_r}=\bigl[\nabla_{y_l}g_2(y)\bigr]_r.
\label{eqa092}
\end{equation}

\noindent With the definition of the third-order derivative tensor, we have
\begin{equation}
\frac{\partial [g_{1l}(X)]_r}{\partial [X]_{a,b}}
=\left[\frac{\partial g_{1l}(X)}{\partial X}\right]_{r,a,b}.
\label{eqa093}
\end{equation}

\noindent By substituting \eqref{eqa092} and \eqref{eqa093} into \eqref{eqa091} and using the definition of the mode-1 product, we can obtain
\[
\aligned
\frac{\partial h(X)}{\partial [X]_{a,b}}
&=\sum_{l=1}^{q}\sum_{r=1}^{p_l}
\left[\frac{\partial g_{1l}(X)}{\partial X}\right]_{r,a,b}
\Bigl[\nabla_{y_l}g_2(y)\Big|_{y=g_1(X)}\Bigr]_r\\
&=\sum_{l=1}^{q}
\left[\frac{\partial g_{1l}(X)}{\partial X}\bar\times_1
\nabla_{y_l}g_2(y)\Big|_{y=g_1(X)}\right]_{a,b}
\endaligned
\]

\noindent which together with $[\nabla_X h(X)]_{a,b}=\partial h(X)/\partial[X]_{a,b}$ completes the proof of Lemma \ref{lem1}.
\end{proof}

\section{Proof of Lemma \ref{lem2}}\label{apx2}
\begin{proof}
Because $\Wset$ is compact and convex, $\Omega$ is also compact and convex. Since the $\softplus$ function is infinitely differentiable, it follows from the forward propagation \eqref{eqa001} and \eqref{eqa006} that $x_i(t)$ is infinitely differentiable with respect to $\bm W$ for $t=1,\dots,T$. Therefore, the loss function $J(\bm W)$ is twice continuously differentiable, and its Hessian tensor $\nabla_{\bm W}^2J(\bm W)$ is continuous on $\Omega$. Because $\Omega$ is compact, there exists a constant $L_J>0$ such that
\[
\sup_{\bm W\in\Omega}
\|\nabla_{\bm W}^2J(\bm W)\|_F
\leq L_J.
\]

\noindent Therefore, for any $\bm U,\bm V\in\Omega$, by employing the convexity of $\Omega$ and the mean value theorem, we can obtain
\[
\left\|
\nabla_{\bm W}J(\bm U)
-
\nabla_{\bm W}J(\bm V)
\right\|_F
\leq
L_J\|\bm U-\bm V\|_F.
\]

\noindent According to the definition of $\bm g(\bm W)$, we have
\[
\aligned
\|\bm g(\bm U)-\bm g(\bm V)\|_F
&=
\left\|
\nabla_{\bm W}J(\bm U)
-
\nabla_{\bm W}J(\bm V)
\right\|_F\\
&\leq
L_J
\|\bm U-\bm V\|_F.
\endaligned
\]

\noindent Thus, \eqref{eqa039} holds for $L=L_J$. Next, for any $U,V\in\Wset$, we stack them as $\bm U_c=\col(U,\dots,U)$ and $\bm V_c=\col(V,\dots,V)$, which also belong to $\Omega$. From \eqref{eqa038} and the Cauchy-Schwarz inequality, we obtain
\[
\aligned
\|\nabla F(U)-\nabla F(V)\|_F
&=
\left\|
\sum_{i=1}^{N}
\bigl(
g_i(\bm U_c)-g_i(\bm V_c)
\bigr)
\right\|_F\\
&\leq
\sqrt N
\|\bm g(\bm U_c)-\bm g(\bm V_c)\|_F\\
&\leq
\sqrt N
L \|\bm U_c-\bm V_c\|_F
\endaligned
\]

\noindent to which we leverage $\|\bm U_c-\bm V_c\|_F=\sqrt N\|U-V\|_F$ to obtain \eqref{eqa040} and thus finish the proof of Lemma \ref{lem2}.
\end{proof}

\section{Proof of Lemma \ref{lem4}}\label{apx3}

\begin{proof}
For $k=0$, $W_i(0)\in\Wset$ holds for all $i\in\Vset$. Suppose that $W_i(k)\in\Wset$ holds for all $i\in\Vset$ at some $k\ge0$. From \eqref{eqa046} and the result 1) of Lemma \ref{lem3}, we can directly obtain $\tilde W_i(k)\in\Wset$, $i\in\Vset$. Moreover, since $B$ is nonnegative and row stochastic, $W_i(k+1)$ in \eqref{eqa047} is a convex combination of $\tilde W_j(k)$, $j\in\mathcal N_i\cup\{i\}$. By the convexity of $\Wset$, it follows that $W_i(k+1)\in\Wset$, $i\in\Vset$. Therefore, by induction, $W_i(k)\in\Wset$ and $\tilde W_i(k)\in\Wset$ hold for all $i\in\Vset$ and $k\ge0$. Furthermore, because $\bar W(k)$ is a convex combination of $W_1(k),\dots,W_N(k)$, the convexity of $\Wset$ also implies that $\bar W(k)\in\Wset$ holds for all $k\ge0$. Finally, $\bm W(k)\in\Omega$ and $\col(\bar W(k),\dots,\bar W(k))\in\Omega$ follow from the definition of $\Omega$, which finished the proof.
\end{proof}

\section{Proof of Lemma \ref{lem5}}\label{apx4}
\begin{proof}
By summing \eqref{eqa048} over $i=1,\dots,N$ and using the column-stochasticity of $B$, we can obtain
$
\sum_{i=1}^{N}Z_i(k+1)
=
\sum_{i=1}^{N}Z_i(k)
+
\sum_{i=1}^{N}g_i(\bm W(k+1))
-
\sum_{i=1}^{N}g_i(\bm W(k))$.
Because $Z_i(0)=g_i(\bm W(0))$, we can employ the induction method to arrive at \eqref{eqa051}. We stack $N$ copies of the average parameter $\bar W(k)$ as $\bm W_c(k)
=
\col
\bigl(
\bar W(k),\dots,\bar W(k)
\bigr)$ 
and denote $r_k=\bar Z(k)-\nabla F(\bar W(k))/N$. By \eqref{eqa051} and \eqref{eqa038}, we can obtain $r_k
=
\frac{1}{N}
\sum_{i=1}^{N}
\left[
g_i(\bm W(k))
-
g_i(\bm W_c(k))
\right]$. 
By using the Cauchy-Schwarz inequality, we can obtain
\begin{equation}
    \label{eqa094}
    \aligned
\|r_k\|_F^2
&\leq
\frac{1}{N}
\sum_{i=1}^{N}
\left\|
g_i(\bm W(k))
-
g_i(\bm W_c(k))
\right\|_F^2
\\
&=
\frac{1}{N}
\left\|
\bm g(\bm W(k))
-
\bm g(\bm W_c(k))
\right\|_F^2.
\endaligned
\end{equation}

\noindent With Lemma \ref{lem4}, we obtain  $\bm W(k),\bm W_c(k)\in\Omega$. By applying 
\eqref{eqa039} to $\bm W(k)$ and $\bm W_c(k)$, we can obtain
$\|
\bm g(\bm W(k))
-
\bm g(\bm W_c(k))
\|_F \leq L \|
\bm W(k)
-
\bm W_c(k)
\|_F$, which is substituted into \eqref{eqa094} to yield $\|r_k\|_F^2
\leq
L^2
\|\bm W(k)-\bm W_c(k)\|_F^2/N
=
L^2 a_k/N$. Further, based on $Z_i(k)-\nabla F(\bar W(k))/N=Z_i(k)-\bar Z(k)+r_k$, we can obtain
$\sum_{i=1}^{N}
\left \|Z_i(k)- \nabla F(\bar W(k))/N\right \|_F^2
=
\sum_{i=1}^{N}
\|Z_i(k)-\bar Z(k)\|_F^2
+
N\|r_k\|_F^2+
2\langle
\sum_{i=1}^{N}
\bigl(Z_i(k)-\bar Z(k)\bigr),
r_k
\rangle_F$, to which we substitute $\sum_{i=1}^{N}(Z_i(k)-\bar Z(k))=0_{n_x\times n_x}$ and $\|r_k\|_F^2
\leq 
L^2 a_k/N$ to derive 
\[
\sum_{i=1}^{N}
\left \|Z_i(k)- \nabla F(\bar W(k))/N\right \|_F^2 \leq b_k+L^2 a_k.
\]

\noindent which finally proves \eqref{eqa052}.
\end{proof}

\section{Proof of Lemma \ref{lem6}}\label{apx5}
\begin{proof}
With \eqref{eqa047}, we leverage the column-stochasticity of $B$ to have $\bar W(k+1)=
\frac{1}{N}
\sum_{i=1}^{N}\tilde W_i(k)
=
\bar W(k)+\bar\Delta(k)$ where $\bar\Delta(k)=\frac{1}{N}\sum_{i=1}^{N}\Delta_i(k)$. By applying the result 2) of Lemma \ref{lem3} to \eqref{eqa046} with $X=W_i(k)-\alpha Z_i(k)$, $Y=\tilde W_i(k)$, and $U=W_i(k)\in\Wset$, we can derive $
\langle W_i(k)-\alpha Z_i(k)-\tilde W_i(k),\,W_i(k)-\tilde W_i(k)\rangle_F\leq 0$, into which we substitute $W_i(k)-\tilde W_i(k)=-\Delta_i(k)$ to obtain $\langle
-\Delta_i(k)-\alpha Z_i(k),
-\Delta_i(k)\rangle_F
\leq 0$. This is equivalent to
\begin{equation}
\langle
Z_i(k),\Delta_i(k)
\rangle_F
\leq
-\frac{1}{\alpha}
\|\Delta_i(k)\|_F^2.
\label{eqa095}
\end{equation}

\noindent By Lemma \ref{lem2}, $\nabla F$ is $NL$-Lipschitz on $\Wset$. Since $\Wset$ is convex, for any $X,Y\in\Wset$, the segment $X+\tau(Y-X)$, $\tau\in[0,1]$, lies in $\Wset$, and the descent lemma \cite[Lemma 1.2.3]{n:04} implies
\begin{equation}
    \label{eqa096}
F(Y)-F(X)
\leq
\left\langle
\nabla F(X),Y-X
\right\rangle_F
+
\frac{NL}{2}\|Y-X\|_F^2.
\end{equation}

\noindent By taking $X=\bar W(k)$ and $Y=\bar W(k+1)$ in \eqref{eqa096} and using $\bar W(k+1)-\bar W(k)=\bar\Delta(k)$, we obtain
\begin{equation}
    \label{eqa097}
    \aligned
F(\bar W(k+1))
\leq&
F(\bar W(k))
+
\left\langle
\nabla F(\bar W(k)),
\bar\Delta(k)
\right\rangle_F\\
&+
\frac{NL}{2}
\|\bar\Delta(k)\|_F^2.
\endaligned
\end{equation}

\noindent
Furthermore, because of $\bar\Delta(k)=\frac{1}{N} \sum_{i=1}^{N}\Delta_i(k)$, we can arrive at 
$\langle\nabla F(\bar W(k)),\bar\Delta(k) \rangle_F
    =\sum_{i=1}^{N}\langle\nabla F(\bar W(k))/N-Z_i(k),\Delta_i(k)\rangle_F+\sum_{i=1}^{N}\langle Z_i(k),\Delta_i(k)\rangle_F$, to which we employ \eqref{eqa095}, the Cauchy-Schwarz inequality, and \eqref{eqa052} to derive
\begin{equation}
    \label{eqa098}
\left\langle
\nabla F(\bar W(k)),
\bar\Delta(k)
\right\rangle_F
\leq
-\frac{1}{\alpha}s_k
+
\sqrt{b_k+L^2a_k}\sqrt{s_k}.
\end{equation}

\noindent Then, we apply the Young's inequality to \eqref{eqa098} to obtain
\begin{equation}
    \label{eqa099}
    \aligned
\left\langle
\nabla F(\bar W(k)),
\bar\Delta(k)
\right\rangle_F
&\leq -\frac{1}{\alpha}s_k
+
\frac{\alpha}{2}
\left(
b_k+L^2a_k
\right)+\frac{1}{2\alpha}s_k\\
& \leq -\frac{1}{2\alpha}s_k
+
\frac{\alpha}{2}
\left(
b_k+L^2a_k
\right).
    \endaligned
\end{equation}

\noindent
Moreover, by combining the definition of $\bar\Delta(k)$ and the Cauchy-Schwarz inequality, we have
\begin{equation}
\label{eqa100}
\|\bar\Delta(k)\|_F^2
\leq
\frac{1}{N}
\sum_{i=1}^{N}\|\Delta_i(k)\|_F^2
=
\frac{1}{N}s_k.
\end{equation}

\noindent By combining \eqref{eqa097}, \eqref{eqa099}, and \eqref{eqa100}, we can have
\[
F(\bar W(k+1))
\leq
F(\bar W(k))
-
\frac{1-\alpha L}{2\alpha}s_k+ 
\frac{\alpha L^2}{2}a_k
+
\frac{\alpha}{2}b_k.
\]

\noindent
Due to $\alpha\leq\frac{1}{2L}$, we have $1-\alpha L\ge\frac{1}{2}$, which proves \eqref{eqa053}.
\end{proof}

\section{Proof of Lemma \ref{lem7}}\label{apx6}
\begin{proof}
Let $\mathcal Q=\frac{1}{N}\mathbf 1_N\mathbf 1_N^\top\otimes I_{n_x}$ and $\mathcal B=B\otimes I_{n_x}$. From \eqref{eqa041}, we have
\begin{equation}
\label{eqa101}
\mathcal B\mathcal Q
=
\mathcal Q\mathcal B
=
\mathcal Q.
\end{equation}

\noindent Moreover, since $\mathcal Q$ is an orthogonal projector, $\|I_{Nn_x}-\mathcal Q\|_2=1$ holds, and it follows from \eqref{eqa042} that $\|\mathcal B-\mathcal Q\|_2=\|B-\frac{1}{N}\mathbf 1_N\mathbf 1_N^\top\|_2=\rho$. We stack the auxiliary variables and the projected updates as $\bm Z(k)=\col(Z_1(k),\dots,Z_N(k))$ and $\bm\Delta(k)=\col(\Delta_1(k),\dots,\Delta_N(k))$, respectively, and stack the disagreement variables as
\[
\aligned
E_W(k)
&=
\col
\bigl(
W_1(k)-\bar W(k),
\dots,
W_N(k)-\bar W(k)
\bigr)\\
E_Z(k)
&=
\col
\bigl(
Z_1(k)-\bar Z(k),
\dots,
Z_N(k)-\bar Z(k)
\bigr).
\endaligned
\]

\noindent Then, it follows that $E_W(k)=(I_{Nn_x}-\mathcal Q)\bm W(k)$, $E_Z(k)=(I_{Nn_x}-\mathcal Q)\bm Z(k)$, $\|E_W(k)\|_F^2=a_k$, and $\|E_Z(k)\|_F^2=b_k$. By the definition of $\Delta_i(k)$, the parameter update \eqref{eqa047} can be written in the stacked form of
\begin{equation}
\label{eqa102}
\bm W(k+1)
=
\mathcal B\bigl(\bm W(k)+\bm\Delta(k)\bigr).
\end{equation}

\noindent By multiplying $I_{Nn_x}-\mathcal Q$ on both sides of \eqref{eqa102}, we can obtain
$E_W(k+1)
=
(I_{Nn_x}-\mathcal Q)\mathcal B(
\bm W(k)+\bm\Delta(k))$, to which we use \eqref{eqa101} to arrive at $E_W(k+1)
=
(\mathcal B-\mathcal Q)
(
\bm W(k)+\bm\Delta(k)
)$. This together with $\bm W(k)=E_W(k)+\mathcal Q\bm W(k)$ can lead to
$E_W(k+1)
=
(\mathcal B-\mathcal Q)
(
E_W(k)+\bm\Delta(k)
)+ (\mathcal B-\mathcal Q)\mathcal Q\bm W(k)$, to which we employ $(\mathcal B-\mathcal Q)\mathcal Q=0$ to derive $E_W(k+1)=
(\mathcal B-\mathcal Q)(
E_W(k)+\bm\Delta(k))$. By using $\|\mathcal B-\mathcal Q\|_2=\rho$, we first have $a_{k+1}
=
\|E_W(k+1)\|_F^2
\leq
\rho^2
\|
E_W(k)+\bm\Delta(k)
\|_F^2$. For any $\varepsilon>0$, we use the Young's inequality to obtain
\[
\aligned
\left\|
E_W(k)+\bm\Delta(k)
\right\|_F^2
\leq&
(1+\varepsilon)\|E_W(k)\|_F^2\\
&+
(1+1/\varepsilon)
\|\bm\Delta(k)\|_F^2.
\endaligned
\]
Therefore, it follows
$a_{k+1}
\leq
\rho^2(1+\varepsilon)a_k
+
\rho^2
\left(1+1/\varepsilon\right)s_k$. 
By choosing $\varepsilon=(1-\rho^2)/(2\rho^2)$, we can arrive at $\rho^2(1+\varepsilon)=q$ and $\rho^2(1+1/\varepsilon)=c_x$. Hence, we can finally obtain \eqref{eqa054}. 
From \eqref{eqa048}, the update of the auxiliary variables can be also written in the stacked form of
$\bm Z(k+1)=\mathcal B\bm Z(k)+\bm g(\bm W(k+1))-\bm g(\bm W(k))$, to which we apply \eqref{eqa101} to obtain
\[
\aligned
E_Z(k+1)
={}&
(\mathcal B-\mathcal Q)E_Z(k)
\\
&+
(I_{Nn_x}-\mathcal Q)
\left[
\bm g(\bm W(k+1))
-
\bm g(\bm W(k))
\right].
\endaligned
\]
By using $\|\mathcal B-\mathcal Q\|_2=\rho$, $\|I_{Nn_x}-\mathcal Q\|_2=1$, and the Young's inequality, we can obtain
$b_{k+1}
\leq
(1+\varepsilon)\rho^2 b_k+
(1+1/\varepsilon)
\|\bm g(\bm W(k+1))-\bm g(\bm W(k))\|_F^2
$ for any $\varepsilon>0$. By choosing $\varepsilon=(1-\rho^2)/(2\rho^2)$, we have $(1+\varepsilon)\rho^2=q$ and $1+1/\varepsilon=c_g$, which directly yields
\begin{equation}
\label{eqa103}
b_{k+1}
\leq
q b_k+
c_g
\|
\bm g(\bm W(k+1))
-
\bm g(\bm W(k))
\|_F^2.
\end{equation}
From \eqref{eqa102}, we can arrive at $\bm W(k+1)-\bm W(k)
=
(\mathcal B-I_{Nn_x})\bm W(k)
+\mathcal B\bm\Delta(k)$, to which we substitute 
$\bm W(k)=E_W(k)+\mathcal Q\bm W(k)$ and \eqref{eqa101} to derive
\[
\aligned
\bm W(k+1)-\bm W(k)
&=
(\mathcal B-I_{Nn_x})E_W(k)
+\mathcal B\bm\Delta(k)\\
&~~~+(\mathcal B-I_{Nn_x}) \mathcal Q\bm W(k)\\
&=
(\mathcal B-I_{Nn_x})E_W(k)
+\mathcal B\bm\Delta(k).
\endaligned
\]

\noindent
Since $B$ is symmetric and doubly stochastic, it follows $\|\mathcal B\|_2\leq1$ and $\|\mathcal B-I_{Nn_x}\|_2\leq2$. Therefore, we can obtain
$\|\bm W(k+1)-\bm W(k)
\|_F^2
\leq
8a_k+2s_k$. This together with \eqref{eqa039} directly yields
$\|\bm g(\bm W(k+1))-\bm g(\bm W(k))\|_F^2\leq 8L^2a_k+2L^2s_k$, which is substituted into \eqref{eqa103} to prove \eqref{eqa055}. Thus, we have finished the proof of Lemma \ref{lem7}.
\end{proof}

\section{Proof of Lemma \ref{lem8}}\label{apx7}
\begin{proof}
From the definition of the projected-gradient mapping, we can obtain that $\Gamma(W)=0_{n_x \times n_x}$ is equivalent to $W=\Pi_{\Wset}\bigl(W-\nabla F(W)\bigr)$. By the result 2) of Lemma \ref{lem3}, this is equivalent to $W\in\Wset$ and $
-\nabla F(W)
\in
N_{\Wset}(W)$, 
which is equivalent to $
0_{n_x \times n_x}
\in
\nabla F(W)+N_{\Wset}(W)$, namely, $W$ satisfies the condition \eqref{eqa005} and is thus a stationary point of the constrained optimization problem \eqref{eqa004}. 
Therefore, we have completed the proof of Lemma \ref{lem8},
\end{proof}

\end{document}